\documentclass[aps,twocolumn,superscriptaddress,longbibliography]{revtex4-2}

\usepackage{amsmath,amssymb,bm,bbm,mathrsfs,braket,color,graphicx,float,comment,amsfonts,dsfont,multirow,extarrows,mathrsfs}
\usepackage{enumitem}

\usepackage[colorlinks,citecolor=blue,urlcolor=blue]{hyperref}

\DeclareMathAlphabet\mathbfcal{OMS}{cmsy}{b}{n}

\begin{document}

\title{Fermionic mixed-state entanglement from correlations alone}

\author{Ali G. Moghaddam}\email{a.ghorbanzade@gmail.com}
\affiliation{Department of Applied Physics, Aalto University, FI-00076 Espoo, Finland}
\affiliation{Computational Physics Laboratory, Physics Unit, Faculty of Engineering and
Natural Sciences, Tampere University, FI-33014 Tampere, Finland}
\affiliation{Helsinki Institute of Physics P.O. Box 64, FI-00014, Finland}

\author{Saeed H. Abedinpour}
\affiliation{Department of Physics, Institute for Advanced Studies in Basic Sciences (IASBS), Zanjan 45137-66731, Iran}
\affiliation{Computational Physics Laboratory, Physics Unit, Faculty of Engineering and
Natural Sciences, Tampere University, FI-33014 Tampere, Finland}

\author{Teemu Ojanen}
\affiliation{Computational Physics Laboratory, Physics Unit, Faculty of Engineering and
Natural Sciences, Tampere University, FI-33014 Tampere, Finland}
\affiliation{Helsinki Institute of Physics P.O. Box 64, FI-00014, Finland}

\begin{abstract}
Entanglement is a central resource in quantum information science and a key diagnostic of many-body systems, yet quantifying it for mixed states remains a formidable challenge.
Even computable measures such as the logarithmic negativity require the full many-body density matrix.
Two-point correlations, by contrast, are efficiently computable with standard many-body methods and routinely measured in quantum simulators.
Here we develop a framework for detecting and estimating mixed-state entanglement in interacting fermionic systems from two-point correlations alone, and obtain easily computable expressions in terms of the correlation matrix that apply to any fermionic state.
The indicators form three families, parameterized by a R\'enyi index, which are non-negative, vanish if and only if the inter-subsystem correlations vanish, and are independent of the Fock basis choice.
For suitable index ranges, all indicators are provably monotone under non-selective local orbital measurements for arbitrary states, and one family is moreover non-increasing under general local Gaussian channels.
A no-go result shows that no such indicator can be monotone under selective local orbital measurements, so our indicators attain the strongest monotonicity possible within this framework.
Simulations of free and interacting fermionic chains, including topological and strongly correlated regimes, show how well the indicators capture mixed-state entanglement.
Our results clarify both the power and the fundamental limits of the correlation matrix as a probe of entanglement beyond pure states, turning it, already available from standard calculations and experiments, into a practical tool for studying mixed-state entanglement in many-body systems, quantum simulators and quantum computers.
\end{abstract}

\maketitle

\section{Introduction}\label{sec:intro}

Entanglement is one of the defining resources of quantum information science if not the only. It underlies
quantum teleportation and quantum key distribution, enables the speedups of quantum
algorithms, and is central to quantum error correction and quantum
metrology \cite{Horodecki2009RMP,NielsenChuang}. Beyond quantum technologies, entanglement
has become a powerful lens on many-body physics, diagnosing quantum phases,
criticality and topological order, and characterizing thermalization and its breakdown
in out-of-equilibrium dynamics \cite{Amico2008RMP,Calabrese2004,Laflorencie2016,Wen2017RMP}.
Quantifying entanglement, however, is a mathematically demanding task. A satisfactory
entanglement measure must vanish on separable states and must not increase under local
operations and classical communication (LOCC) \cite{Vidal2000,PlenioVirmani2007}. Only for
bipartite pure states is the situation fully settled where, the von Neumann entanglement entropy of a reduced density matrix, is the the standard measure
consistent with these requirements \cite{Horodecki2009RMP,NielsenChuang,Nishioka2018RMP}.

For mixed states, which arise naturally at finite temperature, in open and noisy systems, and for subsystems of larger systems, the problem is considerably harder. Deciding whether a general mixed state is separable is computationally intractable, and most entanglement measures, such as the entanglement of formation, require an optimization over all decompositions of the state. There are nevertheless computable entanglement monotones that avoid any optimization, most prominently the logarithmic negativity based on the partial transpose \cite{VidalWerner2002,Plenio2005} and its fermionic counterpart based on the partial time reversal \cite{Shapourian2017}. Even these quantities, however, require access to the full many-body density matrix and operations on it, such as the partial transpose, in a Hilbert space whose dimension grows exponentially with system size. For interacting systems, this makes them prohibitively expensive to compute beyond small sizes and, even more severely, to measure in experiments, where reconstructing the density matrix requires full state tomography \cite{ParisRehacek2004,Haffner2005,Haah2017,aaronson2018shadow,Huang2020,Elben2023,Eisert2020}.

Single-particle correlations offer an attractive way around this obstacle. For free
fermions, the reduced density matrix is fully determined by the two-point correlation
matrix, and entanglement entropies follow from its spectrum \cite{Peschel2003,PeschelEisler2009,Casini_2009}.
Correlation matrices contain only $N^2$ entries for $N$ modes and are routinely accessible
in experiments, e.g., in quantum simulators based on ultracold atoms and superconducting
qubits. This has motivated a range of correlation-based approaches to entanglement,
including approximations of the entanglement entropy of interacting fermions by the
free-fermion formula and its corrections \cite{InteractingCorrelationEntropy2023},
bounds and relations involving particle-number fluctuations \cite{KlichLevitov2009,SongRachelLeHur2012,Poyhonen2022,Szczepan2025},
and the fermionic negativity of free-fermion states \cite{Shapourian2017,EislerZimboras2015}.
For genuinely interacting and mixed states, however, it has remained almost unexplored to see what a correlation-matrix-based quantity can say about the mixed-state entanglement.

In this work, we establish a rigorous framework for detecting mixed-state entanglement in
arbitrary, interacting fermionic systems from the correlation matrix alone. Our construction builds on three fundamental properties that we identify below. First, every state $\rho$ has a unique
\emph{Gaussianized} counterpart $\rho_G$ with the same correlation matrix, which connects the
many-body state to its single-particle data in a mathematically precise way. Second,
\emph{parity superselection} forces the inter-subsystem block of the correlation matrix to
vanish for every separable state. Since \emph{Gaussianization} commutes with decoupling the
subsystems, the uncorrelated reference is obtained at the level of the correlation
matrix simply by pinching out this block, and any suitable comparison between the
correlation matrix and its pinched counterpart certifies entanglement of $\rho$ itself.
Third, Gaussianization also commutes with the relevant local operations, namely local
Gaussian unitaries and non-selective orbital measurements, which allows us to prove
monotonicity for general, non-Gaussian states.

\begin{figure*}[t]
    \centering
    \includegraphics[width=0.9\linewidth]{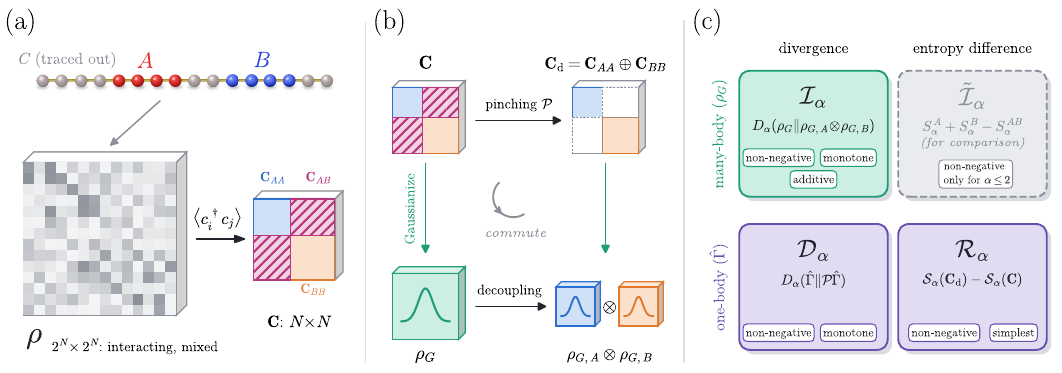}
    \caption{\textbf{Correlation-based detection of mixed-state entanglement}
    (a) A fermionic system is divided into subsystems $A$ and $B$, possibly at finite temperature or embedded in a larger system whose remainder $C$ is traced out. The many-body state $\rho$ of $A\cup B$, generally interacting and mixed, lives in a $2^N$-dimensional Fock space and is accessible only through full tomography. The indicators instead use only the $N\times N$ correlation matrix $C_{ij}=\langle c_i^\dagger c_j\rangle$, whose inter-subsystem block ${\bf C}_{AB}$ (hatched) carries the correlations between $A$ and $B$.
    (b) Because of the parity superselection rule, every separable state has ${\bf C}_{AB}=0$.The uncorrelated reference is therefore obtained by pinching ${\bf C}$ to ${\bf C}_{\rm d}={\bf C}_{AA}\oplus{\bf C}_{BB}$. Pinching and Gaussianization commute since the Gaussian state associated with ${\bf C}_{\rm d}$ is precisely the product $\rho_{G,A}\otimes\rho_{G,B}$ of the marginals of the Gaussianized state $\rho_G$.  
    (c) The resulting indicators, organized by the level at which the comparison is made, many-body ($\rho_G$ versus $\rho_{G,A}\otimes\rho_{G,B}$) or one-body (the generalized one-body density matrix $\hat\Gamma$ versus its pinching $\mathcal P\hat\Gamma$), and by its form, a R\'enyi divergence or a difference of R\'enyi entropies. The two divergence-based indicators are non-negative and monotone under local Gaussian operations, while $\mathcal R_\alpha$ is non-negative for all $\alpha$ and is monotonic under local measurements for $\alpha \leq 1$. The entropy-based $\tilde{\mathcal I}_\alpha$ serves only for comparison, as it is non-negative only for $\alpha\le2$. 
    }
    \label{fig:schematic}    
\end{figure*}

Building on this framework, illustrated in Fig.~\ref{fig:schematic}, we introduce three families of \emph{entanglement indicators}, parameterized by a R\'enyi index $\alpha$ and computable from the correlation matrix alone.
Two of them are based on R\'enyi divergences, defined at the many-body level through the Gaussianized state and at the single-particle level through the generalized one-body density matrix, respectively.
The third and simplest family is a difference of one-body R\'enyi entropies. 
For $\alpha=1$, all of them reduce to the mutual information of the Gaussianized state, $I_{\rho_G}(A:B)={\cal S}({\bf C}_A)+{\cal S}({\bf C}_B)-{\cal S}({\bf C})$, up to a normalization by the number of modes for the one-body families.
All three are non-negative, vanish if and only if the inter-subsystem quantum correlations vanish, and are therefore faithful on Gaussian states.
They are also invariant under local changes of Fock basis, i.e., under local single-particle unitaries.
The two divergence-based families are, moreover, provably non-increasing under non-selective local orbital measurements, for any state and for ranges of $\alpha$ where the \emph{data-processing inequality} holds, and the many-body family is monotone even under general local Gaussian channels.
The one-body entropy difference retains non-negativity and faithfulness for all $\alpha$.
Its monotonicity is guaranteed at $\alpha=1$, and we additionally prove it for $0<\alpha<1$, although data processing does not apply to it.
We further show that no correlation-based indicator faithful to the inter-subsystem correlations can be monotone under selective local orbital measurements, averaged over outcomes, for general states.
Non-selective monotonicity is therefore the strongest attainable notion.
Taken together, these results provide efficient and experimentally accessible tools for witnessing mixed-state entanglement in both free and interacting fermionic systems, as we demonstrate numerically for several prototypical one-dimensional models.

On the theoretical side, our results clarify both the capabilities and the limitations of two-point correlations as diagnostics of mixed-state entanglement.  On the practical side, they offer a highly efficient way to explore entanglement numerically. Since the correlation matrix is the equal-time single-particle Green's function, the indicators can be evaluated directly from the output of standard many-body methods, such as quantum Monte Carlo, density-matrix renormalization group (DMRG), and dynamical mean-field theory, without ever constructing the many-body density matrix. Perhaps most importantly, they open a path toward the experimental detection of entanglement in many-body systems and their multi-qubit realizations on analog and digital quantum computers, where full tomography is typically inaccessible or prohibitively costly.

The paper is organized as follows.
In Sec.~\ref{sec:indicators} we introduce the Gaussianized state and construct the correlation-based indicators of mixed-state entanglement, both at the many-body and the one-body level.
Section~\ref{sec:properties} establishes their properties, including non-negativity, faithfulness, invariance under local single-particle unitaries and monotonicity under local Gaussian operations and orbital measurements.
In Sec.~\ref{sec:numerics} we benchmark the indicators against the logarithmic negativity, first for free-fermion chains and then for the interacting $t$--$V$ chain using exact diagonalization.
We discuss the implications and prospects of our results in Sec.~\ref{sec:discussion} and conclude in Sec.~\ref{sec:conclusions}.
More technical details, including the determinant formulas for the indicators and their relations for pure states, are given in the Appendices.

\section{Correlation-based mixed-state entanglement indicators}
\label{sec:indicators}
Consider a general fermionic system of $N$ modes in a state $\rho$, which may be mixed and
interacting, and which conserves particle number (the parity-conserving case follows by
replacing ${\bf C}$ with the Majorana covariance matrix). Its single-particle content is
encoded in the correlation matrix $C_{ij}=\mathrm{Tr}(\rho\, c_i^\dagger c_j)$. Among all
states with this correlation matrix there is a unique Gaussian one, $\rho_G$, which also
has the maximal von Neumann entropy. 
 We call $\rho_G$ the Gaussianized state associated
with $\rho$, and it is fully determined by the correlation matrix through
\begin{equation}
\rho_G=\det(\mathbbm 1-{\bf C})\,
e^{-\sum_{ij} h_{ij}\, c_j^\dagger c_i},
\quad
{\bf h}=\ln\!\big({\bf C}^{-1}-\mathbbm 1\big),
\label{eq:rhoG_main}
\end{equation}
where ${\bf h}$ plays the role of an entanglement (modular) Hamiltonian.
Importantly, Gaussianization ($\rho \to \rho_G$) commutes with the partial
trace, since the reduced state of $\rho_G$ on a region $X$ is the Gaussian state with
correlation matrix ${\bf C}_{XX}$.

Our starting point is the observation that, under the parity superselection rule, a separable state $\rho=\sum_k p_k\,\rho_A^{(k)}\otimes\rho_B^{(k)}$ has local components that commute with the local parities.  Hence every single fermionic operator has vanishing local expectation value, $\mathrm{Tr}(\rho_A^{(k)}c^\dagger_{i_A})=0$, and the inter-subsystem block of the correlation matrix vanishes,
\begin{equation}
({\bf C}_{AB})_{ij}=\sum_k p_k\,
\mathrm{Tr}\big(\rho_A^{(k)}c^\dagger_{i_A}\big)\,
\mathrm{Tr}\big(\rho_B^{(k)}c_{j_B}\big)=0 .
\label{eq:CAB_zero}
\end{equation}
A block-diagonal ${\bf C}$, in turn, implies a product Gaussianized state,
$\rho_G=\rho_{G,A}\otimes\rho_{G,B}$. Consequently, any quantity that depends only on
${\bf C}$ and vanishes whenever ${\bf C}_{AB}=0$ can serve as an entanglement indicator
for an arbitrary interacting $\rho$, and a nonzero value certifies entanglement. Such an
indicator is most useful when it is, in addition, non-negative and vanishes \emph{only}
for ${\bf C}_{AB}=0$.

The central object in what follows is the decoupled (pinched) correlation matrix of the
two subsystems, ${\bf C}_{\rm d}={\bf C}_{AA}\oplus{\bf C}_{BB}$, which is also the
correlation matrix of the product Gaussian state $\rho_{G,A}\otimes\rho_{G,B}$. We
introduce three families of indicators, $\mathcal I_\alpha$, $\mathcal D_\alpha$ and
$\mathcal R_\alpha$, each comparing ${\bf C}$ with ${\bf C}_{\rm d}$ and all computable
from $N\times N$ matrices. All three are non-negative and vanish if and only if
${\bf C}_{AB}=0$; they therefore vanish on all separable states and are faithful on
Gaussian states. All three are also invariant under local single-particle unitaries,
$c_i\to\sum_j(U_A\oplus U_B)_{ij}c_j$, which leave the spectra of ${\bf C}$,
${\bf C}_{AA}$ and ${\bf C}_{BB}$ unchanged for any $\rho$ and allow an arbitrary change of
orbital basis within each subsystem. This invariance cannot be extended beyond
single-particle transformations, since interacting unitaries mix two-point with
higher-order correlators. The families differ in their monotonicity and additivity, as
summarized in Table \ref{tab:indicators}. We first define them below; detailed proofs
follow in the subsequent sections.

\begin{table*}[t]
\centering
\begin{tabular}{lcccc}
\hline\hline
 & $\mathcal I_\alpha$ & $\tilde{\mathcal I}_\alpha$ & $\mathcal D_\alpha$ & $\mathcal R_\alpha$ \\
\hline
Level & many-body & many-body & one-body & one-body \\
Type & divergence & entropy difference & divergence & entropy difference \\
Non-negative & \checkmark & $\alpha\le2$ & \checkmark & \checkmark \\
Vanishes iff ${\bf C}_{AB}=0$ & \checkmark & $\alpha\le2$ & \checkmark & \checkmark \\
Local Gaussian unitaries & invariant & invariant & invariant & invariant \\
Local orbital measurements & non-increasing & $\alpha\le1 $ & non-increasing & $\alpha\le1 $ \\
Local Gaussian channels & non-increasing & $\alpha=1$ & $\times$ & $\times$ \\
Discarding modes (SSA analogue) \hspace{1 cm} & \checkmark & $\alpha=1 $ & $\times$ & $\times$ \\
Additive & \checkmark & \checkmark & $\times$ & $\times$ \\
\hline\hline
\end{tabular}
\caption{Properties of the correlation-based indicators. Divergence-based quantities are
considered within the data-processing ranges of $\alpha$. The symbol $\times$ indicates
that the property does not hold in general. 
}
\label{tab:indicators}
\end{table*}

\subsection{Gaussianized R\'enyi divergence $\mathcal I_\alpha$}
The first family is
\begin{equation}
  \mathcal I_\alpha(A{:}B)=D_\alpha\big(\rho_G\,\big\|\,\rho_{G,A}\otimes\rho_{G,B}\big),
\end{equation}
i.e., the divergence-based R\'enyi mutual information of the Gaussianized state \cite{footnote2}. Here,
$D_\alpha$ denotes either the Petz ($0<\alpha\le2$) \cite{Petz1986,Hiai2011} or the
sandwiched ($\alpha\ge1/2$) R\'enyi
divergence \cite{MullerLennert2013,beigi2013sandwiched,FrankLieb2013,Wilde2014},
\begin{align}
    D^{\rm P}_\alpha(\rho\,\|\,\sigma) &= \frac{1}{\alpha-1}\ln\mathrm{Tr}\big[\rho^\alpha\,\sigma^{1-\alpha}\big], \\
    D^{\rm S}_\alpha(\rho\,\|\,\sigma) &= \frac{1}{\alpha-1}\ln\mathrm{Tr}\Big[\big(\sigma^{\frac{1-\alpha}{2\alpha}}\,\rho\,\sigma^{\frac{1-\alpha}{2\alpha}}\big)^\alpha\Big],
\end{align}
with the indicated ranges of $\alpha$ being those for which data processing
holds \cite{Tomamichel2016}. Although defined on $2^N$-dimensional states,
$\mathcal I_\alpha$ reduces exactly to determinants of $N\times N$ matrices built from
${\bf C}$ and ${\bf C}_{\rm d}$ (see Appendix \ref{app:I_alpha}). In addition to the properties shared by all three families, such as non-negativity and invariance under local changes of the Fock basis, $\mathcal{I}_\alpha$ is non-increasing under arbitrary local Gaussian channels, including non-selective measurements of orbital occupations.
It is also additive, so that adding uncorrelated (spectator) modes to either subsystem leaves it unchanged. That the R\'enyi mutual
information of Gaussian states can be computed from correlation matrices has been noted
before \cite{kudler2024renyi,kudler2024PRL}. Here, however, we apply it to the
Gaussianized state of an arbitrary interacting (non-Gaussian) state, where, by the
superselection argument above, it becomes an entanglement indicator for $\rho$ itself.

The divergence form turns out to be essential. Its natural many-body counterpart, the
\emph{Gaussianized R\'enyi entropy difference}
\begin{equation}\label{eq:Gaussianized_tilde_I}
  \tilde{\mathcal I}_\alpha(A{:}B)=S_\alpha(\rho_{G,A})+S_\alpha(\rho_{G,B})-S_\alpha(\rho_G),
\end{equation}
with $S_\alpha(\rho)=\tfrac{1}{1-\alpha}\ln\mathrm{Tr}\,\rho^\alpha$, has shortcomings
that we discuss below. We first note that, like $\mathcal I_\alpha$, it can be obtained
from correlation matrices alone, since for Gaussian states
\begin{equation}
    S_\alpha(\rho_G)=\frac{1}{1-\alpha}\mathrm{Tr}\ln\big[{\bf C}^\alpha+(\mathbbm 1-{\bf C})^\alpha\big],
\end{equation}
and similarly for the marginals with ${\bf C}\to{\bf C}_{AA},{\bf C}_{BB}$. Note that $\ln$
and $\mathrm{Tr}$ are interchanged between the two forms: since $\rho_G$ is a product over
natural orbitals, the $2^N$-dimensional Fock-space trace factorizes, and
$\ln\mathrm{Tr}_{\rm Fock}\,\rho_G^\alpha=\mathrm{Tr}_{\rm sp}\ln[{\bf C}^\alpha+(\mathbbm 1-{\bf C})^\alpha]$,
with the latter trace over the $N$-dimensional single-particle space.

For genuinely Gaussian states, $\tilde{\mathcal I}_\alpha$ has been studied in the context
of subadditivity of R\'enyi entropies, where it was shown to be non-negative only for
$\alpha\le2$, with counterexamples for $\alpha>2$ \cite{Camilo2019PRB}. Here, instead, we
evaluate $\tilde{\mathcal I}_\alpha$ on the Gaussianized state of an arbitrary $\rho$ and
consider it as an entanglement indicator. Since it can become negative for $\alpha>2$ and
is not guaranteed to be non-increasing under local measurements for $\alpha>1$, the
divergence-based $\mathcal I_\alpha$ is preferable in every respect considered here. We
therefore use $\tilde{\mathcal I}_\alpha$ only as a point of comparison.

\subsection{One-body R\'enyi divergence $\mathcal D_\alpha$}
The second family is defined directly at the single-particle level, without reference to
a many-body state,
\begin{equation}
  \mathcal D_\alpha=D_\alpha\big(\hat\Gamma\,\big\|\,\mathcal P\hat\Gamma\big),\qquad
  \hat\Gamma=\tfrac1N\big[{\bf C}\oplus({\mathbbm 1}-{\bf C})\big],
\end{equation}
where $\hat\Gamma$ is the normalized generalized one-body density
matrix \cite{BlaizotRipka1986,BachLiebLossSolovej1994,BachLiebSolovej1994}. It is a
legitimate density matrix on the $2N$-dimensional particle--hole space. It is Hermitian,
since ${\bf C}$ is. It has unit trace, since
$\mathrm{Tr}\,{\bf C}+\mathrm{Tr}(\mathbbm 1-{\bf C})=N$. It is also positive semidefinite,
since $0\le{\bf C}\le\mathbbm 1$ for any state. This can also be seen, assuming an annihilation operator $A=\sum_i v_i c_i$ for an arbitrary $N$-dimensional
vector $v$, which leads to $v^\dagger{\bf C}v=\mathrm{Tr}(\rho A^\dagger A)\ge0$ and
$v^\dagger(\mathbbm 1-{\bf C})v=\mathrm{Tr}(\rho AA^\dagger)\ge0$. Therefore, the eigenvalues of $\hat{\Gamma}$,
$\lambda_k/N$ and $(1-\lambda_k)/N$, form a probability distribution over the particle and
hole occupations of the natural orbitals. The reference $\mathcal P\hat\Gamma$ is the
$A|B$ pinching of $\hat\Gamma$,
\begin{equation}
  \mathcal P\hat\Gamma = \tfrac1N\big[{\bf C}_{\rm d}\oplus(\mathbbm 1-{\bf C}_{\rm d})\big],
\end{equation}
which is again a density matrix, since pinching preserves positivity and trace \cite{Bhatia2000Pinching,Hayashi2002}. 
By directly plugging the expressions of $\hat\Gamma$ and $\mathcal P\hat\Gamma$ in Petz divergent formula, we obtain 
\begin{align}
    {\cal D}_{\alpha} = \frac{1}{\alpha-1}\,
\ln\big(\tfrac1N\mathrm{Tr}\,{\bf M}_\alpha\big),
\end{align}
where 
\begin{align} \label{eq:M_alpha_Petz}
    {\bf M}^{\rm P}_\alpha={\bf C}^\alpha{\bf C}_{\rm d}^{1-\alpha}+(\mathbbm 1-{\bf C})^\alpha(\mathbbm 1-{\bf C}_{\rm d})^{1-\alpha}.
\end{align}

Like
$\mathcal I_\alpha$, its one-body counterpart $\mathcal D_\alpha$ is non-increasing under local non-selective
orbital measurements. Because of the $1/N$ normalization, however, it is not additive and
is diluted by uncorrelated spectator modes. By adding $k$ such modes rescales it by a factor
of order $N/(N+k)$, an effect that is negligible only when $k\ll N$.

\subsection{One-body R\'enyi entropy difference $\mathcal R_\alpha$}
The third family is
\begin{align} 
  \mathcal R_\alpha&=\mathcal S_\alpha({\bf C}_{\rm d})-\mathcal S_\alpha({\bf C}),\label{eq:Renyi_for_correlations}\\
  \mathcal S_\alpha({\bf C})&=\frac{1}{1-\alpha}\ln\mathrm{Tr}\big[{\bf C}^\alpha+({\mathbbm 1}-{\bf C})^\alpha\big].
\end{align}
It can be easily checked that, up to an $N$-dependent constant, $\mathcal S_\alpha({\bf C})$ is the R\'enyi entropy
$H_\alpha(\hat\Gamma)=\frac{1}{1-\alpha}\ln\mathrm{Tr}\,\hat\Gamma^\alpha$ \cite{footnote1}, so that
\begin{align}
    \mathcal R_\alpha=H_\alpha(\mathcal P\hat\Gamma)-H_\alpha(\hat\Gamma)
\end{align}
Thus $\mathcal R_\alpha$ is the
entropy-difference counterpart of $\mathcal D_\alpha$, exactly as
$\tilde{\mathcal I}_\alpha$ is that of $\mathcal I_\alpha$. Unlike
$\tilde{\mathcal I}_\alpha$, however, it remains non-negative and faithful for all
$\alpha$, which is why we retain it as a family of indicators in its own right. It is
also the simplest of the three, requiring only the spectra of ${\bf C}$ and
${\bf C}_{\rm d}$. Its limitations are that it shares the spectator dilution of
$\mathcal D_\alpha$ and, unlike $\mathcal I_\alpha$ and $\mathcal D_\alpha$, is not
guaranteed to be non-increasing under local measurements for $\alpha>1$.

\subsection{von Neumann limit of the indicators}\label{sec:vN_limit}
The four quantities compare ${\bf C}$ with ${\bf C}_{\rm d}$ in different ways, yet at
$\alpha=1$ they all reduce, up to normalization, to the von Neumann mutual information of
the Gaussianized state:
\begin{equation}
  \mathcal I_1=\tilde{\mathcal I}_1=I_{\rho_G}(A{:}B),\qquad
  \mathcal D_1=\mathcal R_1=\tfrac{1}{N}I_{\rho_G}(A{:}B) .
\end{equation}
To see this, note that in the limit $\alpha\to1$, L'H\^opital's rule reduces both
$D^{\rm P}_\alpha$ and $D^{\rm S}_\alpha$ to the Umegaki quantum relative entropy
\begin{equation}\label{eq:relative_entropy}
  D_1(\rho\,\|\,\sigma)=\mathrm{Tr}\big[\rho(\ln\rho-\ln\sigma)\big].
\end{equation}
For $\mathcal I_\alpha$, this gives
$\mathcal I_1=S_{\rm vN}(\rho_{G,A})+S_{\rm vN}(\rho_{G,B})-S_{\rm vN}(\rho_G)=I_{\rho_G}(A{:}B)$,
which coincides with $\tilde{\mathcal I}_1$, since all R\'enyi entropies reduce to the von
Neumann entropy at $\alpha=1$. For $\mathcal D_\alpha$, since $\ln(\mathcal P\hat\Gamma)$
is block diagonal, Eq. \eqref{eq:relative_entropy} yields the pinching
identity \cite{Baumgratz2014}:
\begin{equation}
  D_1\big(\hat\Gamma\,\|\,\mathcal P\hat\Gamma\big)=H(\mathcal P\hat\Gamma)-H(\hat\Gamma),
  \quad H(X)=-\mathrm{Tr}\,X\ln X .
\end{equation}
Using the eigenvalues $\lambda_i/N$ and $(1-\lambda_i)/N$ of $\hat\Gamma$, the $\ln N$
terms cancel, and we obtain
\begin{equation}\label{eq:D_alpha_1}
  \mathcal D_1=\frac1N\Big[\mathcal S({\bf C}_{AA})+\mathcal S({\bf C}_{BB})-\mathcal S({\bf C})\Big],
\end{equation}
with
\begin{equation}\label{eq:vN_for_correlations}
  \mathcal S({\bf C})=-\mathrm{Tr}\big[{\bf C}\ln{\bf C}+(\mathbbm 1-{\bf C})\ln(\mathbbm 1-{\bf C})\big].
\end{equation}
For a Gaussian state, the von Neumann entropy of the reduced density matrix on any region
$X$ equals $\mathcal S({\bf C}_{XX})$ \cite{Peschel2003,PeschelEisler2009}, which implies
$\mathcal D_1=\tfrac{1}{N}I_{\rho_G}(A{:}B)$. Finally, although $\mathcal S_\alpha({\bf C})$ itself
diverges as $\ln N/(1-\alpha)$ for $\alpha\to1$, this state-independent term cancels in
$\mathcal R_\alpha$, and we find
$\mathcal R_1=\tfrac1N\big[\mathcal S({\bf C}_{\rm d})-\mathcal S({\bf C})\big]$, which
coincides with Eq. \eqref{eq:D_alpha_1}, thus ${\cal R}_1 = D_{1} $ as stated in the beginning of this subsection.

For $\alpha\ne1$, by contrast, the four quantities genuinely differ, and it is in this
regime that the distinctions of Table \ref{tab:indicators} appear. These distinctions are
more than a technicality. Replacing the divergence in $\mathcal I_\alpha$ by a difference
of R\'enyi entropies yields $\tilde{\mathcal I}_\alpha$, which loses positivity and
faithfulness beyond $\alpha=2$ and monotonicity beyond $\alpha=1$. The divergence-based
$\mathcal I_\alpha$ and $\mathcal D_\alpha$, in contrast, retain all of these properties,
with only $\mathcal D_\alpha$ lacking additivity, while $\mathcal R_\alpha$ retains
positivity and faithfulness for all $\alpha$.

\section{Properties of the indicators}
\label{sec:properties}

In this section, we first prove that the indicators are non-negative and faithful to
${\bf C}_{AB}$, and then examine their behavior under local operations, namely local
single-particle unitaries, local Gaussian channels and local orbital measurements.

\subsection{Non-negativity and faithfulness}
\label{sec:Non-negativity}
We show that $\mathcal I_\alpha$, $\mathcal D_\alpha$ and $\mathcal R_\alpha$ are
non-negative and vanish if and only if ${\bf C}_{AB}=0$. For mutual-information-like
quantities, non-negativity is the analogue of subadditivity of the entropy, while the
second property implies that the indicators vanish on all separable states and are
faithful on Gaussian states, for which ${\bf C}_{AB}=0$ is equivalent to separability.

We have seen that both
$\mathcal I_\alpha$ and $\mathcal D_\alpha$ are
expressed in terms of
R\'enyi divergences,
between $\rho_G$ and
$\rho_{G,A}\otimes\rho_{G,B}$ and between $\hat\Gamma$ and $\mathcal P\hat\Gamma$,
respectively. For $0<\alpha\le2$ (Petz) and $\alpha\ge1/2$ (sandwiched), both divergences
satisfy the \emph{data-processing inequality} \cite{Petz1986,FrankLieb2013,Tomamichel2016}
\begin{equation}\label{eq:data_processing}
  D_\alpha(\rho\,\|\,\sigma)\ge D_\alpha\big[\Phi(\rho)\,\|\,\Phi(\sigma)\big]
\end{equation}
for any completely positive trace-preserving
(CPTP) map $\Phi$. This single inequality underlies most of the 
desired properties for the two divergence-based indicators ${\cal I}_\alpha$ and ${\cal D}_\alpha$ as described below.

The non-negativity follows
from Eq. \eqref{eq:data_processing} by choosing the channel to be the trace map $X\mapsto\mathrm{Tr}\,X$. This map sends both normalized arguments to $1$ which implies $D_\alpha(\rho\|\sigma)\ge D_\alpha(1\|1)=0$.
Hence $\mathcal I_\alpha\ge0$ and $\mathcal D_\alpha\ge0$. Moreover, both divergences
vanish if and only if their two arguments coincide \cite{Tomamichel2016}. 
In other words, the equality part in $D_\alpha(\rho\|\sigma)\ge 0$ holds if and only if $\rho \equiv \sigma$.
For
$\mathcal I_\alpha$, since a Gaussian state is uniquely determined by its correlation
matrix, $\rho_G=\rho_{G,A}\otimes\rho_{G,B}$ holds if and only if
${\bf C}={\bf C}_{\rm d}$. For $\mathcal D_\alpha$, $\hat\Gamma=\mathcal P\hat\Gamma$ is
directly equivalent to ${\bf C}={\bf C}_{\rm d}$. Therefore, in both cases, the indicator vanishes
if and only if ${\bf C}_{AB}=0$.

This contrasts with the entropy-based $\tilde{\mathcal I}_\alpha$, whose non-negativity
is equivalent to subadditivity of the R\'enyi entropy,
$S_\alpha(\rho_{G,A})+S_\alpha(\rho_{G,B})\ge S_\alpha(\rho_G)$. For fermionic Gaussian
states, this holds only for $\alpha\le2$, with counterexamples for
$\alpha>2$ \cite{Camilo2019PRB}. Hence $\tilde{\mathcal I}_\alpha$ is guaranteed to be
non-negative only in this range, whereas $\mathcal I_\alpha$ is non-negative throughout
the data-processing range.

In the case of indicator 
$\mathcal R_\alpha$,
there is no divergence available, and we 
can use majorization arguments to prove the non-negativity. In fact, we only need to compare the spectra of ${\bf C}$ and
${\bf C}_{\rm d}$, both of which lie in $[0,1]$ since $0\le{\bf C}\le\mathbbm 1$. Because
${\bf C}_{\rm d}$ is a pinching of ${\bf C}$, the Schur--Horn theorem implies that its
spectrum is majorized by that of ${\bf C}$,
$\lambda({\bf C}_{\rm d})\prec\lambda({\bf C})$ \cite{MarshallOlkin2011,Bhatia1997}. By
the Hardy--Littlewood--P\'olya inequality, $\bm x\prec\bm y$ implies
$\sum_i f(x_i)\le\sum_i f(y_i)$ for any convex $f$, and the reverse inequality for any
concave $f$ \cite{HLP1929,HLP1952}. For $\alpha>1$, $f_\alpha(x)=x^\alpha+(1-x)^\alpha$
is convex on $[0,1]$, so $\mathrm{Tr}\,f_\alpha({\bf C}_{\rm d})\le\mathrm{Tr}\,f_\alpha({\bf C})$. The negative prefactor $1/(1-\alpha)$ in $\mathcal S_\alpha$ then gives
$\mathcal S_\alpha({\bf C}_{\rm d})\ge\mathcal S_\alpha({\bf C})$. For $0<\alpha<1$,
$f_\alpha$ is concave and the prefactor positive, which leads to the same conclusion, and
$\alpha=1$ follows by continuity. Hence $\mathcal R_\alpha\ge0$ for all $\alpha>0$.

To prove faithfulness of $\mathcal R_\alpha$, we note that $f_\alpha$ is strictly convex
($\alpha>1$) or strictly concave ($0<\alpha<1$) on $(0,1)$, as is the binary entropy
$h(x)=-x\ln x-(1-x)\ln(1-x)$ that enters at $\alpha=1$. Equality in the
Hardy--Littlewood--P\'olya inequality then requires the two spectra to coincide up to
permutation, which in particular implies $\mathrm{Tr}\,{\bf C}^2=\mathrm{Tr}\,{\bf C}_{\rm d}^2$.
Since $\mathrm{Tr}\,{\bf C}^2=\mathrm{Tr}\,{\bf C}_{\rm d}^2+2\,\mathrm{Tr}\big({\bf C}_{AB}{\bf C}_{AB}^\dagger\big)$,
this is possible only if ${\bf C}_{AB}=0$. Thus $\mathcal R_\alpha$ also vanishes if and
only if ${\bf C}_{AB}=0$.

\subsection{Behavior under local operations}

We consider local operations $\Lambda$ satisfying two conditions. First, their Heisenberg
action maps single-particle bilinears $c_i^\dagger c_j$ to bilinears, possibly plus
constants. The output correlation matrix is then a function of ${\bf C}$ alone, for any
state $\rho$ (Gaussian or otherwise), since no Wick factorization is needed. Consequently,
$\Lambda(\rho)$ and $\Lambda(\rho_G)$ have the same correlation matrix, so that
$[\Lambda(\rho)]_G=[\Lambda(\rho_G)]_G$, although $\Lambda(\rho_G)$ itself need not be necessarily Gaussian. Second, $\Lambda$ acts locally on the two subsystems without
mixing modes of $A$ and $B$, thus $\Lambda=\Lambda_A\otimes\Lambda_B$. This guarantees that $\Lambda$ maps the decoupled reference,
$\rho_{G,A}\otimes\rho_{G,B}$ or $\mathcal P\hat\Gamma$, to the decoupled reference of
the output, which is what the monotonicity arguments below require.

Both requirements are essential. The second is the obvious one: a single-particle
transformation that mixes modes of $A$ and $B$, such as a beam-splitter-like hopping
across the cut, can create ${\bf C}_{AB}$ from a product state and thus generate genuine
entanglement. The first is more subtle. A local unitary generated by an interacting
Hamiltonian maps $c_i^\dagger c_j$ onto four-point and higher-order operators, so that the
transformed ${\bf C}$ is no longer determined by ${\bf C}$. Such unitaries can create or
remove ${\bf C}_{AB}$ without changing the entanglement between $A$ and $B$, and no
${\bf C}$-based quantity can be invariant under them.

A further subtlety arises for measurements. A basic requirement for any entanglement
measure $E$ is \emph{monotonicity}: entanglement must not increase under local operations,
since these cannot create correlations across the cut. For measurements, however, this
requirement can be formulated in different ways, depending on how the outcomes $k$, with
probabilities $p_k$ and post-measurement states $\rho_k$, are used:
\begin{enumerate}
  \item[(a)] \emph{Non-selective}: the outcomes are discarded, and one requires
  $E\big(\sum_k p_k\rho_k\big)\le E(\rho)$.
  \item[(b)] \emph{Selective on average} (strong monotonicity): $E$ is evaluated in each
  branch and then averaged, $\sum_k p_k E(\rho_k)\le E(\rho)$.
  \item[(c)] \emph{Post-selected}: a single branch $k$ is kept, and one requires $E(\rho_k)\le E(\rho)$ for each outcome.
\end{enumerate}
Condition (c) cannot hold for any reasonable entanglement measure, since local filtering
can concentrate entanglement into individual branches. Condition (b) is the standard
requirement in entanglement theory, and it implies (a) for convex $E$.

For correlation-based indicators and non-Gaussian $\rho$, however, condition (b) can fail.
To see this, let ${\bf C}^{(k)}$ denote the correlation matrix of the post-measurement state for outcome $k$.
The cross correlations $\langle c^\dagger_{iA}c_{jB}\rangle$ between unmeasured orbitals commute with the measured occupations.
Averaging over the outcomes therefore returns their values before the measurement, $\sum_k p_k{\bf C}^{(k)}_{AB}={\bf C}_{AB}$, where ${\bf C}_{AB}$ is restricted to unmeasured orbitals.
Each ${\bf C}^{(k)}_{AB}$ can be finite, so that every branch yields a positive indicator.
Contributions of different sign, however, can even cancel in the average, so that ${\bf C}_{AB}=0$, and with it the indicator before the measurement, vanishes identically.
The averaged indicator after the measurement can then exceeds its initial value.

This can be illustrated best by a simple example of an state consisting of three fermionic modes as 
\begin{align}
\rho&=\tfrac12\,|0\rangle\langle0|_{a_1}\otimes|\psi_+\rangle\langle\psi_+|
  +\tfrac12\,|1\rangle\langle1|_{a_1}\otimes|\psi_-\rangle\langle\psi_-|,\\
  &|\psi_\pm\rangle=\tfrac{1}{\sqrt2}\big(|1_{a_2}0_b\rangle\pm|0_{a_2}1_b\rangle\big),
\end{align}
with $a_1,a_2\in A$ and $b\in B$. Here $A$ and $B$ share one of two Bell-like states,
and the occupation of the local mode $a_1$ records which one. The state is therefore
entangled. Yet the cross correlations of the two Bell-like states,
$\langle c_{a_2}^\dagger c_b\rangle=\pm\tfrac12$, cancel, so that ${\bf C}_{AB}=0$ and all
indicators vanish. Measuring $n_{a_1}$ reveals the Bell-like state in each branch, where
the indicators are then strictly positive. Taken at face value, the indicators would thus
suggest that a local measurement has increased the entanglement on average. This is an
artifact since the entanglement was actually present all along, but hidden in higher-order correlations
between $\hat n_{a_1}$ and $c_{a_2}^\dagger c_b$, which are invisible to ${\bf C}$. Only after the measurement, the entanglement became visible in the two-point function, but this signals the failure of the indicator as a monotone.

We therefore focus on non-selective measurements, condition (a), which is the strongest form of monotonicity attainable by correlation-based indicators for general states, and also the most practical one experimentally, as it requires no post-selection. In the following, we examine each indicator under the local operations identified above: we test invariance under local single-particle unitaries and monotonicity under local
Gaussian channels and non-selective orbital measurements.

\subsection{Local single-particle unitaries}

A local single-particle unitary (or equivalently Gaussian unitary) is generated by a quadratic, number-conserving Hamiltonian that
does not couple $A$ and $B$, $\mathcal W=\exp\big(-i\sum_{ij}h_{ij}c_i^\dagger c_j\big)$
with $h=h_A\oplus h_B$, so that $\mathcal W=\mathcal W_A\otimes\mathcal W_B$. It maps
Gaussian states to Gaussian states and acts on the modes as a single-particle unitary,
$c_i\to\sum_j(U_A\oplus U_B)_{ij}c_j$ with $U_X=e^{-ih_X}$. This
class of unitaries is broad: $U_A$ and $U_B$ range over $U(N_A)\times U(N_B)$, so any change of orbital
basis within each subsystem is allowed, including transformations that are highly
nonlocal inside a subsystem, such as passing to momentum, Wannier or natural orbitals.

Under such a transformation, ${\bf C}$ and ${\bf C}_{\rm d}$ undergo the \emph{same}
unitary rotation,
\begin{equation}\label{eq:unitary-C-Cd}
  {\bf C}\to{\bf W}{\bf C}{\bf W}^\dagger,\qquad
  {\bf C}_{\rm d}\to{\bf W}{\bf C}_{\rm d}{\bf W}^\dagger,
\end{equation}
where the second relation holds because ${\bf W}=U_A^*\oplus U_B^*
$ is block diagonal and therefore does
not mix the blocks ${\bf C}_{AA}$, ${\bf C}_{BB}$ and ${\bf C}_{AB}$. 
As a result, all four indicators are invariant, for two slightly different reasons.
The indicator 
$\mathcal R_\alpha$ and $\tilde{\mathcal I}_\alpha$
based on R\'enyi entropies are functions of the eigenvalues of
${\bf C}$ and ${\bf C}_{\rm d}$ alone. With $f_\alpha(x)=x^\alpha+(1-x)^\alpha$, they
depend on $\mathrm{Tr}\,f_\alpha({\bf X})=\mathrm{Tr}\big[{\bf X}^\alpha+(\mathbbm 1-{\bf X})^\alpha\big]$
and $\mathrm{Tr}\ln f_\alpha({\bf X})$, respectively, for ${\bf X}={\bf C},{\bf C}_{\rm d}$.
A unitary transformation given by Eq. \eqref{eq:unitary-C-Cd} leaves these eigenvalues unchanged, and with them both quantities.

Divergence based indicators $\mathcal I_\alpha$ and $\mathcal D_\alpha$, in contrast, are not functions of the two
spectra separately, since they involve products of non-commuting matrices built from
${\bf C}$ and ${\bf C}_{\rm d}$. Their invariance follows instead from the fact that both
arguments of the divergence are rotated by the \emph{same} unitary. 
At the many-body level, $\mathcal W$ maps $\rho_G$ to $\mathcal W\rho_G\mathcal W^\dagger$,
which is the Gaussian state with correlation matrix ${\bf W}{\bf C}{\bf W}^\dagger$, and,
being local, it maps the product of marginals as
\begin{align}
    \rho_{G,A}\otimes\rho_{G,B} \to 
    \big(\mathcal W_A\rho_{G,A}\mathcal W_A^\dagger\big)
    \otimes
    \big(\mathcal W_B\rho_{G,B}\mathcal W_B^\dagger\big).
\end{align} 
At the one-body level, since the same transformation applies to electron and hole sectors,
we have $\hat\Gamma\to\tilde{\bf W}\hat\Gamma\tilde{\bf W}^\dagger$ with
$\tilde{\bf W}={\bf W}\oplus{\bf W}$. Because $\tilde{\bf W}$ is block diagonal with
respect to $A|B$, it commutes with the pinching,
$\mathcal P(\tilde{\bf W}\hat\Gamma\tilde{\bf W}^\dagger)=\tilde{\bf W}(\mathcal P\hat\Gamma)\tilde{\bf W}^\dagger$.
Finally, R\'enyi divergences are invariant under a common unitary,
$D_\alpha(U\rho U^\dagger\|U\sigma U^\dagger)=D_\alpha(\rho\|\sigma)$, since
$(U\rho U^\dagger)^\alpha=U\rho^\alpha U^\dagger$ and the trace is cyclic. For instance,
$\mathrm{Tr}\big[(U\rho U^\dagger)^\alpha(U\sigma U^\dagger)^{1-\alpha}\big]
=\mathrm{Tr}\big[\rho^\alpha\sigma^{1-\alpha}\big]$ for the Petz divergence, and the same
argument applies to the sandwiched one.

\subsection{Local Gaussian channels}
A local Gaussian channel $\Phi=\Phi_A\otimes\Phi_B$ maps Gaussian states to Gaussian
states, and its action on correlation matrices is determined by ${\bf C}$ alone. Examples
include local Gaussian unitaries, tracing out modes of $A$ or $B$, appending uncorrelated
Gaussian ancilla modes, and local particle loss. Because $\Phi$ maps Gaussian states to
Gaussian states, $\Phi(\rho_G)$ is the Gaussianized state of $\Phi(\rho)$. Because it acts
locally, it maps the reference $\rho_{G,A}\otimes\rho_{G,B}$ to
$\Phi_A(\rho_{G,A})\otimes\Phi_B(\rho_{G,B})$, which is precisely the product of the
marginals of $\Phi(\rho_G)$. Data processing, Eq. \eqref{eq:data_processing}, then gives
\begin{equation}
  \mathcal I_\alpha\big[\Phi(\rho)\big]
  =D_\alpha\big[\Phi(\rho_G)\,\big\|\,\Phi(\rho_{G,A}\otimes\rho_{G,B})\big]
  \le\mathcal I_\alpha(\rho).
\end{equation}
In particular, choosing $\Phi$ to be the partial trace over a part $C$ of the system
yields the analogue of strong subadditivity,
$\mathcal I_\alpha(A{:}BC)\ge\mathcal I_\alpha(A{:}B)$.

Among the four quantities, Gaussianized R\'enyi divergence $\mathcal I_\alpha$ is the only one that is monotone under
all local Gaussian channels for every $\alpha$ in the data-processing range. For
$\mathcal D_\alpha$ and $\mathcal R_\alpha$, the obstruction is the normalization $1/N$,
which changes whenever a channel removes or adds modes. The simplest illustration is a
spectator mode, i.e., a mode uncorrelated with the rest of the system, for instance an
empty orbital appended to $A$. Such a mode does not change the entanglement between $A$
and $B$, and $\mathcal I_\alpha$, being additive, is indeed unaffected by it. At
$\alpha=1$, however, $\mathcal D_1=\mathcal R_1=I_{\rho_G}(A{:}B)/N$, so adding $k$
spectator modes reduces both by the factor $N/(N+k)$, while tracing them out increases
them by the inverse factor. 
The same dilution occurs for $\alpha\ne1$,
although not as a simple rescaling. Each empty spectator mode
adds $f_\alpha(0)=1$ to both traces in $\mathcal R_\alpha$. A similar behavior occurs in $\mathcal D_\alpha$. Finally, $\tilde{\mathcal I}_\alpha$ is additive and coincides with $\mathcal I_1$ at
$\alpha=1$, but for $\alpha\ne1$ its monotonicity under partial trace is equivalent to
strong subadditivity of the R\'enyi entropy, which is
violated beyond $\alpha\approx1.3$ for fermionic Gaussian states \cite{Camilo2019PRB}.

\subsection{Local orbital measurements}
A local measurement may involve orbitals in both subsystems. Since occupations of
orbitals in $A$ and in $B$ commute, such a measurement can be carried out as a
measurement in $A$ followed by one in $B$. Since all indicators are symmetric under
exchange of two subsystems $A\leftrightarrow B$, it suffices then to show monotonicity for measurements in $A$. The
same result then applies to the measurement in $B$, and the combined measurement,
consisting of orbitals in both subsystems, is
obtained by applying it twice.

We therefore consider a non-selective measurement of the occupations
$\hat n_k=d_k^\dagger d_k$ of a set of orthonormal orbitals $\{|\phi_k\rangle\}$
supported in $A$, where $d_k=\sum_i\langle i|\phi_k\rangle\,c_i$, a convention under
which ${\bf C}$ transforms covariantly. Let ${\bf P}_k=|\phi_k\rangle\langle\phi_k|$,
${\bf P}=\sum_k{\bf P}_k$, and ${\bf Q}=\mathbbm 1-{\bf P}$ be the projectors onto the
individual measured orbitals, all measured orbitals, and the unmeasured orbitals,
respectively; the latter include all orbitals of $B$. The measurement removes all
coherences between measured and unmeasured orbitals, as well as among the measured
orbitals themselves, so that
\begin{equation}\label{eq:measurement_update}
  {\bf C}_{\rm meas}=\sum_k{\bf P}_k{\bf C}{\bf P}_k+{\bf Q}{\bf C}{\bf Q}
  =\begin{pmatrix}
    \mathrm{diag}(\{n_k\}) & 0\\
    0 & {\bf Q}\,{\bf C}\,{\bf Q}
  \end{pmatrix},
\end{equation}
where the block form refers to the basis of measured orbitals completed by an
orthonormal basis of the unmeasured subspace, and
$n_k=\langle\phi_k|{\bf C}|\phi_k\rangle$ are the mean occupations. That is, the
unmeasured block is left untouched, while the measured block is replaced by its diagonal
part. We note that this update of correlation matrix is exact for any $\rho$, regardless of being Gaussian or not. We now examine each indicator in turn.

\subsubsection{Monotonicity of ${\cal I}_\alpha$}
Once again, we start with ${\cal I}_\alpha$, the indicator with the strongest
properties. A crucial point is that the measurement channel itself is not Gaussian, even
when it acts on a single orbital, since dephasing a Gaussian state in a mode occupation
generally produces a non-Gaussian state. Nevertheless, data processing can still be
applied by using a different local channel that is Gaussian and has the same effect on
the correlation matrix as the measurement. We call it the \emph{reset channel}
$\mathcal M$. It acts in two steps. First, a local Gaussian unitary $\mathcal W_A$
changes the mode basis of $A$ so that the orbitals to be measured, $|\phi_k\rangle$,
become individual modes $d_k=\sum_{i\in A}\langle i|\phi_k\rangle\,c_i$, the remaining
modes of $A$corresponding to any orthonormal completion of $\{|\phi_k\rangle\}$ within $A$.
Second, each such mode $d_k$ is traced out and replaced by a fresh, uncorrelated mode in
the Gaussian state $\tau_k=n_k\,|1\rangle\langle1|+(1-n_k)\,|0\rangle\langle0|$. In the
rotated basis,
\begin{equation}
  \mathcal M(\rho)=\Big(\bigotimes_k\tau_k\Big)\otimes\mathrm{Tr}_{\{d_k\}}\,\rho .
\end{equation}
Since both steps map Gaussian states to Gaussian states and act only on $A$,
$\mathcal M$ is a local Gaussian channel. Unlike the measurement, it need not conserve
particle number, which is irrelevant here, as $\mathcal M$ serves only as an auxiliary
CPTP map in the data-processing argument.

We can easily see that the channel $\mathcal M$ has the same effect on the correlation
matrix as the measurement, Eq. \eqref{eq:measurement_update}. The fresh modes have
occupations $n_k$ and no correlations with each other or with the rest of the system,
while the correlations among the unmeasured modes are untouched by the partial trace.
Hence $\mathcal M(\rho_G)$ is the Gaussian state with correlation matrix
${\bf C}_{\rm meas}$, i.e., the Gaussianized post-measurement state. Crucially, the same
channel also maps the reference $\rho_{G,A}\otimes\rho_{G,B}$ correctly. The reference
has correlation matrix ${\bf C}_{\rm d}$, whose $A$ block equals ${\bf C}_{AA}$, so the
measured orbitals have the same occupations $n_k$ in both arguments. Since $\mathcal M$
acts only on $A$, it yields $\mathcal M(\rho_{G,A})\otimes\rho_{G,B}$, the Gaussian state
with correlation matrix $({\bf C}_{\rm meas})_{\rm d}$, which is the product of the
post-measurement marginals. Note that $\mathcal M$ is constructed with the occupations
$n_k$ of the given state as fixed parameters, which makes it a linear CPTP map. Because
these occupations coincide for $\rho_G$ and the reference, this single map applies to
both arguments, and data processing, Eq. \eqref{eq:data_processing}, gives
\begin{align}
  \mathcal I_\alpha({\bf C}_{\rm meas})
  &=D_\alpha\big[\mathcal M(\rho_G)\,\big\|\,\mathcal M(\rho_{G,A}\otimes\rho_{G,B})\big] \nonumber\\
  &\le D_\alpha\big(\rho_G\,\big\|\,\rho_{G,A}\otimes\rho_{G,B}\big)
  =\mathcal I_\alpha({\bf C}).
\end{align}
Hence $\mathcal I_\alpha$ is non-increasing under local non-selective orbital
measurements, for any state $\rho$.

\subsubsection{Monotonicity of ${\cal D}_\alpha$}

Next, we consider $\mathcal D_\alpha$, the one-body counterpart of $\mathcal I_\alpha$.
Here, the measurement acts linearly on the one-body density matrix $\hat\Gamma$. Since
$\mathbbm 1=\sum_k{\bf P}_k+{\bf Q}$, the hole block transforms in the same way as the
particle block,
$\mathbbm 1-{\bf C}_{\rm meas}=\sum_k{\bf P}_k(\mathbbm 1-{\bf C}){\bf P}_k+{\bf Q}(\mathbbm 1-{\bf C}){\bf Q}$.
As the number of modes $N$, and hence the normalization of $\hat\Gamma$, is unchanged,
we obtain
\begin{equation}
  \hat\Gamma\;\to\;\hat\Gamma_{\rm meas}=\mathcal M_\Gamma(\hat\Gamma)
  =\sum_k\Pi_k\,\hat\Gamma\,\Pi_k+\Pi_{\bf Q}\,\hat\Gamma\,\Pi_{\bf Q},
\end{equation}
with projectors $\Pi_k={\bf P}_k\oplus{\bf P}_k$ and $\Pi_{\bf Q}={\bf Q}\oplus{\bf Q}$ on
the particle--hole space, associated with each measured mode and with the unmeasured
subspace, respectively. The map $\mathcal M_\Gamma$ is thus itself a pinching, and hence
a CPTP map. The $A|B$ pinching $\mathcal P$ is defined by the projectors
$\mathbbm 1_A\oplus\mathbbm 1_A$ and $\mathbbm 1_B\oplus\mathbbm 1_B$. Since every
${\bf P}_k$ is supported in $A$, the projectors of the two pinchings commute, and so do
the pinchings themselves, $\mathcal M_\Gamma\mathcal P=\mathcal P\mathcal M_\Gamma$.
Data processing then gives
\begin{align}
  \mathcal D_\alpha({\bf C}_{\rm meas})
  &=D_\alpha\big[\mathcal M_\Gamma(\hat\Gamma)\,\big\|\,\mathcal P\mathcal M_\Gamma(\hat\Gamma)\big] \nonumber\\
  &=D_\alpha\big[\mathcal M_\Gamma(\hat\Gamma)\,\big\|\,\mathcal M_\Gamma(\mathcal P\hat\Gamma)\big]
  \le\mathcal D_\alpha({\bf C}).
\end{align}
Hence, like its many-body counterpart, $\mathcal D_\alpha$ is non-increasing under local
non-selective orbital measurements, for any state $\rho$.


\subsubsection{Monotonicity of ${\cal R}_{\alpha}$}
Finally, for $\mathcal R_\alpha$ and $\tilde{\mathcal I}_\alpha$ data processing cannot be applied directly, since neither of them is a divergence. At $\alpha=1$, however, $\mathcal R_1=\mathcal D_1$ and $\tilde{\mathcal I}_1=\mathcal I_1$ (Sec.~\ref{sec:vN_limit}), so both are non-increasing under local orbital measurements, and $\tilde{\mathcal I}_1$ is moreover non-increasing under all local Gaussian channels.

More importantly, the monotonicity of $\mathcal R_\alpha$ can also be proven for $0<\alpha<1$. The proof consists of several steps, of which the following are the most important.
\begin{itemize}
  \item
First, we show that the monotonicity of $\mathcal R_\alpha$ follows from the submodularity of the trace functional ${\cal F}_\alpha({\bf C}) = \mathrm{Tr}\,f_\alpha({\bf C})$ with $f_\alpha(x)=x^\alpha+(1-x)^\alpha$ and $0<\alpha<1$.
  \item
Second, to prove the submodularity of ${\cal F}_\alpha$, we use an integral representation of each of its two terms in terms of $\ln\det\big(\mathbbm{1}+\tfrac{1}{t}{\bf C}\big)$.
  \item
Third, for the integrands obtained in this way, we use the Hadamard--Fischer--Koteljanskii inequality (also known as Koteljanskii's determinant inequality), which states that the principal-submatrix set function $S \mapsto \ln\det({\bf X}_S)$ is submodular for any positive definite matrix ${\bf X}$.
\end{itemize}

To present the proof in detail, we first note that it suffices to show monotonicity under single-orbital measurements, since any multi-orbital measurement can be decomposed into a sequence of single-orbital measurements.
Without loss of generality, we assume that the measured orbital is the first mode of subsystem $A$. This can always be achieved by a local basis change, which leaves the entanglement indicator invariant. We denote the corresponding non-selective measurement channel by $\mathcal M$.
Note that $\mathcal M$ is a pinching with blocks $\{1\}$ and $R$, where $R$ denotes the set of remaining orbitals. It consists of the whole subsystem $B$ together with the unmeasured part of subsystem $A$, which we denote by $R_A$, so that $R=R_A \cup B$.

We leave most of the detailed algebra to Appendix~\ref{app:monotonicity-R}. There, we first show that the inequality
\begin{align}\label{eq:inequality-submodularity-pinching}
{\cal F}_\alpha({\bf C})+{\cal F}_\alpha(\mathcal{P}\mathcal{M}{\bf C})\;\le\;
  {\cal F}_\alpha(\mathcal{P}{\bf C})+{\cal F}_\alpha(\mathcal{M}{\bf C})
\end{align}
implies the monotonicity of ${\cal R}_{\alpha}$ for $0<\alpha<1$.
Inequality~\eqref{eq:inequality-submodularity-pinching} is in fact equivalent to the submodularity of ${\cal F}_\alpha$. The reason is that every pinching keeps the diagonal blocks, e.g., ${\cal F}_\alpha(\mathcal{P}{\bf C}) = {\cal F}_\alpha({\bf C}_A)+{\cal F}_\alpha({\bf C}_B)$. The pinched terms in Eq.~\eqref{eq:inequality-submodularity-pinching} can therefore be expanded in the same way, and after canceling ${\cal F}_\alpha({\bf C}_{1})$ and ${\cal F}_\alpha({\bf C}_{B})$ from both sides, the inequality becomes
\begin{align}
    \label{eq:inequality-submodularity}
{\cal F}_\alpha({\bf C}_{A\cup R})+{\cal F}_\alpha({\bf C}_{A\cap R})\;\le\;
{\cal F}_\alpha({\bf C}_A)+{\cal F}_\alpha({\bf C}_R).
\end{align}
This is the standard definition of submodularity. Here we have used that $A\cup R$ comprises all orbitals of $A$ and $B$, so that ${\bf C}_{A\cup R}={\bf C}$, and that $A\cap R= R_A$. If $A$ contains only the measured orbital, then $R_A=\emptyset$ and we set ${\cal F}_\alpha({\bf C}_\emptyset)=0$, consistent with $\ln\det$ of an empty matrix being zero.

In the next step, we use the integral form
\begin{align}\label{eq:matrix-integral-form}
    \mathrm{Tr}\,{\bf C}^{\alpha} = \frac{\alpha\sin\alpha\pi}{\pi}\int_0^\infty dt\: t^{\alpha-1}\,\ln\det\big(\mathbbm{1}+\tfrac{1}{t}{\bf C}\big),
\end{align}
which holds for $0<\alpha<1$ and any positive semidefinite matrix ${\bf C}$, including its principal submatrices ${\bf C}_S$ on any subset $S$ of indices. It is derived in Appendix~\ref{app:monotonicity-R}.
For $t>0$, the matrix ${\bf X}=\mathbbm{1}+\tfrac{1}{t}{\bf C}$ is positive definite, so Koteljanskii's determinant inequality~\cite{horn2012book}
\begin{align}
\ln\det {\bf X}_{A\cup R} + \ln\det {\bf X}_{A\cap R} \le \ln\det {\bf X}_A + \ln\det {\bf X}_R
\end{align}
holds.
Integrating both sides of this inequality with the positive weight $t^{\alpha-1}$, we find that $S\mapsto\mathrm{Tr}\,{\bf C}_S^\alpha$ is submodular. Since $0\le{\bf C}\le\mathbbm{1}$, the matrix $\mathbbm{1}-{\bf C}$ is also positive semidefinite and satisfies $(\mathbbm{1}-{\bf C})_S=\mathbbm{1}-{\bf C}_S$. The same argument therefore applies to $\mathrm{Tr}\,(\mathbbm{1}-{\bf C}_S)^\alpha$, which establishes the submodularity of ${\cal F}_{\alpha}$ and completes the proof.

\section{Numerical benchmarking of the indicators}
\label{sec:numerics}

\subsection{Free fermions}
We first consider free-fermion models, for which the density matrix is Gaussian, so that
$\rho=\rho_G$. In this case, the indicators are evaluated on the state itself, and the
fermionic logarithmic negativity $\mathcal E$, computed from the same correlation matrix,
provides an exact benchmark. Free fermions moreover allow us to reach large system
sizes, which is particularly useful for resolving the logarithmic scaling characteristic
of critical (metallic) phases of one-dimensional fermionic models.

\subsubsection{Single-band tight-binding chain}

\begin{figure}
    \centering
    \includegraphics[width=0.9\linewidth]{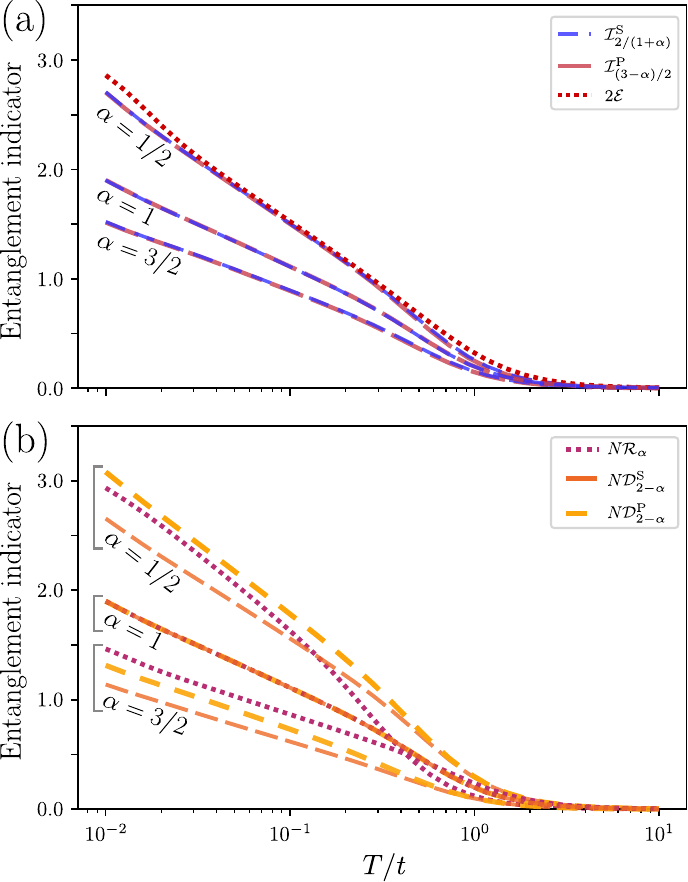} \caption{\textbf{Entanglement in a thermal state of a TB chain.} A one-band tight-binding chain of $L=100$ sites with hopping $t$ at temperature $T$ is divided into two adjacent halves $A$ and $B$, and the entanglement indicators are shown as functions of $T/t$. R\'enyi  orders are matched such that all quantities in each panel coincide for pure states (Appendix \ref{app:pure}). 
    (a) Many-body indicators $\mathcal I^{\rm S}_{2/(1+\alpha)}$ and $\mathcal I^{\rm P}_{(3-\alpha)/2}$ for $\alpha=1/2$, $1$ and $3/2$. The sandwiched and Petz divergences are practically indistinguishable, and for $\alpha=1/2$ both closely follow twice the fermionic logarithmic negativity, $2\mathcal E$. Different values of $\alpha$ differ mainly in magnitude, while showing the same decrease with temperature.
    (b) One-body indicators $N\mathcal R_\alpha$, $N\mathcal D^{\rm S}_{2-\alpha}$ and $N\mathcal D^{\rm P}_{2-\alpha}$, multiplied by the number of modes $N=L$. All three capture the same qualitative behavior and coincide at $\alpha=1$. The only noticeable deviation is that $\mathcal R_\alpha$ decays slightly faster for $\alpha=1/2$ and slightly more slowly for $\alpha=3/2$ than the other two indicators as the temperature increases.}
    \label{fig:thermal-simple-TB}
\end{figure}

We start with a one-dimensional, single-band tight-binding chain ${\cal H}_t=
-t\sum_{i=1}^{L-1}\big(c_i^\dagger c_{i+1}+{\rm h.c.}\big)-\mu\sum_{i=1}^{L} n_i$
with hopping amplitude
$t$ and chemical potential $\mu$. It is held at temperature $T$, and bipartitioned into two halves of equal size $\ell=L/2$.
As a general rule, a finite temperature reduces mixed-state entanglement: as $T$
increases, quantum correlations are progressively masked by thermal mixing, and at high
enough temperature the entanglement vanishes. As shown in
Fig. \ref{fig:thermal-simple-TB}(a), all many-body indicators exhibit this behavior and
decrease in a similar way as a function of $T/t$, by setting Boltzmann constant as $k_B=1$, for the three values
of $\alpha$ considered. Here, each value of $\alpha$ refers to the family of quantities
that coincide on pure states (Appendix \ref{app:pure}),
$\tilde{\mathcal I}_\alpha$, $\mathcal I^{\rm S}_{2/(1+\alpha)}$ and
$\mathcal I^{\rm P}_{(3-\alpha)/2}$. For $\alpha=1/2$, these reduce to $2\mathcal E$ in
the pure limit, and indeed the logarithmic negativity agrees almost perfectly with the
many-body indicators over the whole temperature range. For $\alpha=1$ and $3/2$, the
same trend is observed, with the indicators differing from $\mathcal E$ to a good
approximation only by an overall prefactor. Owing to this matching of R\'enyi orders,
the sandwiched and Petz divergences yield nearly identical results at all temperatures,
and at $\alpha=1$ they coincide exactly, $\mathcal I^{\rm S}_1=\mathcal I^{\rm P}_1$
(Sec. \ref{sec:vN_limit}).

The one-body indicators $\mathcal R_\alpha$ and
$\mathcal D^{\rm S,P}$, corresponding to thermal tight-binding chain are shown in Fig. \ref{fig:thermal-simple-TB}(b). To compare them
with the many-body quantities, we multiply them by the number of modes $N$, which removes
the normalization of $\hat\Gamma$ and is exact at $\alpha=1$. We again use matched
orders: $\mathcal R_\alpha$ is compared with $\mathcal D^{\rm P}_{2-\alpha}$, with which
it coincides exactly in the pure limit, and with $\mathcal D^{\rm S}_{2-\alpha}$, for
which no exact matching exists (Appendix \ref{app:pure}) and we choose
$2-\alpha$ as an educated guess which gives a good agreement. At $\alpha=1$, all three quantities coincide and equal
$I_{\rho_G}(A{:}B)$. For the other values of $\alpha$, all one-body indicators follow
very similar trends, although because of mixedness the exact match $\mathcal R_\alpha=\mathcal D^{\rm P}_{2-\alpha}$ is not valid anymore. The only noticeable qualitative difference, apart from an overall
prefactor, is that $\mathcal R_{1/2}$ decays somewhat faster with temperature, and
$\mathcal R_{3/2}$ somewhat more slowly, than the other indicators, particularly when $T/t \gtrsim 0.1$.

\begin{figure}
    \centering
    \includegraphics[width=0.9\linewidth]{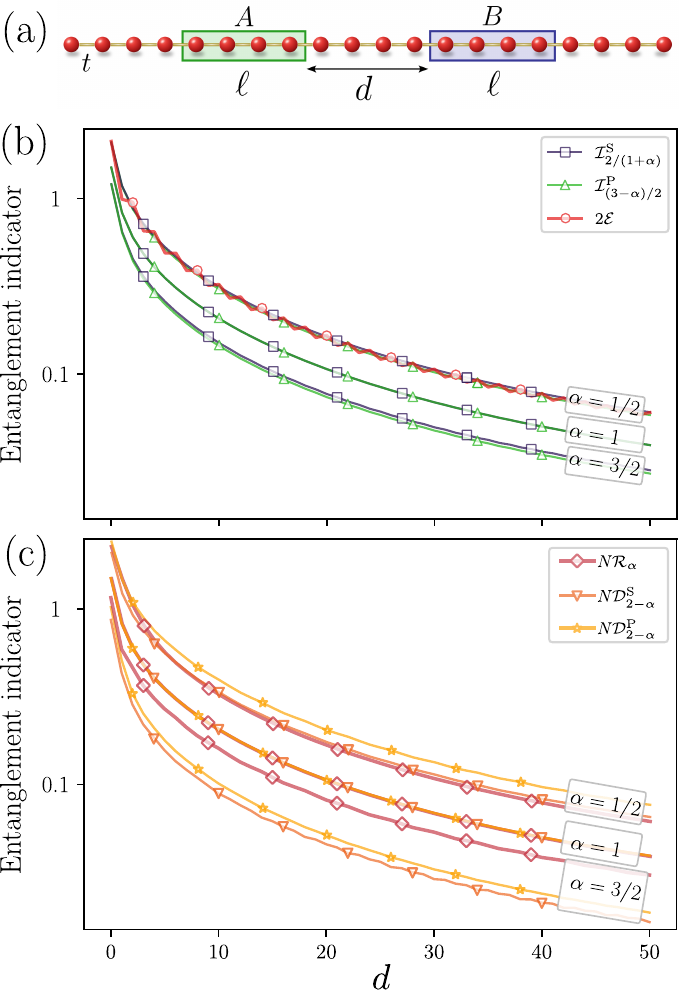}
\caption{{\bf Entanglement between two separated blocks in a tight-binding chain.}
(a) Two blocks $A$ and $B$ of $\ell$ sites each, separated by $d$ sites, are embedded
in a chain of $L$ sites with hopping $t$; the rest of the chain is traced out, leaving
$A\cup B$ in a mixed state.
(b) Many-body indicators $\mathcal I^{\rm S}_{2/(1+\alpha)}$ (squares) and
$\mathcal I^{\rm P}_{(3-\alpha)/2}$ (triangles) as functions of the separation $d$, for
$\alpha=1/2$, $1$ and $3/2$, compared with twice the fermionic logarithmic negativity,
$2\mathcal E$ (circles). The R\'enyi  orders are matched such that all quantities coincide
for pure states, with $2\mathcal E$ corresponding to $\alpha=1/2$.
(c) One-body indicators $N\mathcal R_\alpha$ (diamonds), $N\mathcal D^{\rm S}_{2-\alpha}$
(down triangles) and $N\mathcal D^{\rm P}_{2-\alpha}$ (stars), multiplied by the number
of modes $N=2\ell$ of $A\cup B$. The values used here for the lengths are $L=200$, $\ell=20$ and the ground state of the full system was considered at half filling.}
    \label{fig:TB-separation}
\end{figure}

\begin{figure*}[!]
    \centering
    \includegraphics[width=0.99\linewidth]{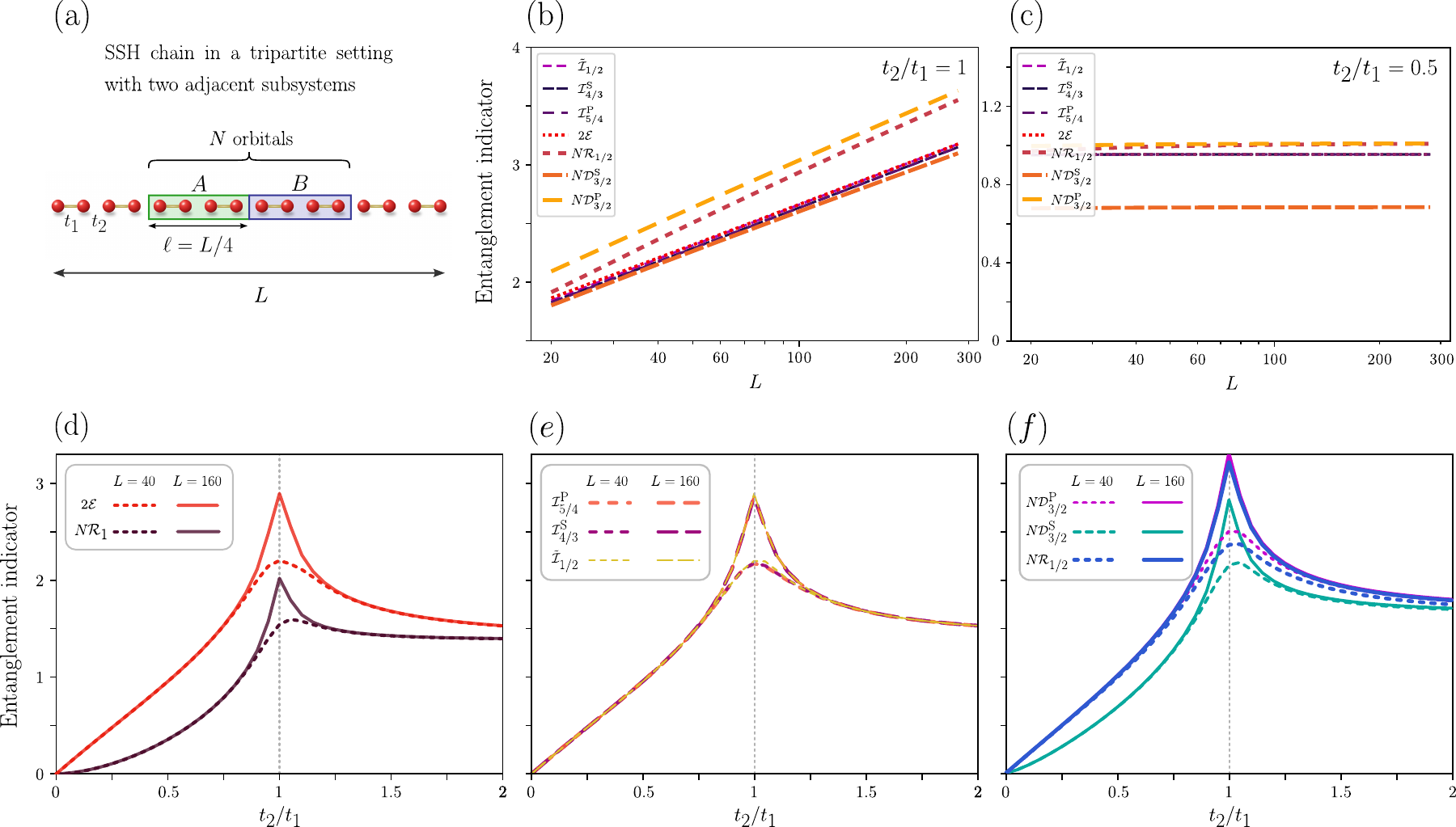}
    \caption{\textbf{Entanglement indicators for an SSH chain in a tripartite geometry.}
    (a) Two adjacent blocks $A$ and $B$, each consisting of $\ell=L/4$ unit cells, are placed at the center of an SSH chain of $L$ unit cells with alternating intra- and inter-cell hoppings $t_1$ and $t_2$; the remaining quarters on both sides are traced out. Since each unit cell contains two orbitals, the subsystem $A\cup B$ comprises $N=L$ orbitals and is in a mixed state.
    (b) All indicators as functions of $L$ at the critical (gapless) point $t_2/t_1=1$, with R\'enyi  orders matched to $\alpha=1/2$: $\tilde{\mathcal I}_{1/2}$, $\mathcal I^{\rm S}_{4/3}$, $\mathcal I^{\rm P}_{5/4}$, $N\mathcal R_{1/2}$, $N\mathcal D^{\rm S}_{3/2}$ and $N\mathcal D^{\rm P}_{3/2}$, compared with twice the fermionic logarithmic negativity, $2\mathcal E$. All indicators grow logarithmically with $L$, as expected for a critical system.
    (c) Same as (b) in the gapped (trivial) phase, $t_2/t_1=0.5$, where all indicators are independent of $L$, in agreement with the area law in one dimension. 
    (d) $2\mathcal E$ and the von Neumann limit $N\mathcal R_1$ as functions of $t_2/t_1$ for $L=40$ and $160$. At $\alpha=1$, all indicators coincide with the mutual information of the Gaussianized state, $N\mathcal R_1=N\mathcal D_1=\mathcal I_1=I_{\rho_G}(A{:}B)$, so only one curve is shown. Both quantities vanish at $t_2=0$, peak at the critical point with a height that grows with $L$, and saturate at an $L$-independent value in the topological phase.
    (e) Many-body indicators with orders matched to $\alpha=1/2$ as functions of $t_2/t_1$. The three are practically indistinguishable and quantitatively reproduce $2\mathcal E$ shown in (d). 
    (f) Corresponding one-body indicators. They follow the same qualitative trend, but their values differ, as expected for a mixed state, for which the pure-state matching of orders is no longer exact.}
    \label{fig:SSH}
\end{figure*}

Next, to probe entanglement in states that are mixed because of the environment rather than
temperature, we embed the two subsystems in a larger system. We take the ground
state of a tight-binding chain of $L=200$ sites at half filling (all negative energy states are filled) and choose two blocks
$A$ and $B$ of $\ell=20$ sites each, separated by $d$ sites, as sketched in
Fig. \ref{fig:TB-separation}(a). Tracing out the rest of the chain leaves $A\cup B$ in a
mixed state, whose entanglement we study as a function of the separation $d$. The
many-body indicators, shown in Fig. \ref{fig:TB-separation}(b) for the matched families
$\mathcal I^{\rm S}_{2/(1+\alpha)}$ and $\mathcal I^{\rm P}_{(3-\alpha)/2}$, decrease
monotonically with $d$. The decay is slower than exponential, consistent with the
algebraic decay of the entanglement between disjoint intervals in a critical (gapless)
chain \cite{Calabrese2011}, apart from weak oscillations at small scales. As in
the thermal case, the sandwiched and Petz divergences are nearly indistinguishable for
all three values of $\alpha$. For $\alpha=1/2$, they again agree closely with twice the
fermionic logarithmic negativity, $2\mathcal E$, over the entire range of separations.
Remarkably, this agreement now holds for a reduced state of a larger system, i.e., far
from the pure limit in which the matching was derived.

The one-body indicators, shown in Fig. \ref{fig:TB-separation}(c) multiplied by the
number of modes $N=2\ell$ of $A\cup B$, display the same qualitative behavior: they
decrease monotonically with $d$, with a slow decay similar to that of their many-body
counterparts. Here we compare $\mathcal R_\alpha$ with $\mathcal D^{\rm P}_{2-\alpha}$,
which coincide for pure states, and, as an empirical choice, with
$\mathcal D^{\rm S}_{2-\alpha}$. At $\alpha=1$, all three coincide with
$I_{\rho_G}(A{:}B)$. For $\alpha\neq1$, they differ mainly by an overall prefactor: for
$\alpha=1/2$, $N\mathcal D^{\rm P}_{3/2}$ lies somewhat above the other two, whereas for
$\alpha=3/2$, $N\mathcal D^{\rm S}_{1/2}$ lies below them. Similar to thermal case, since $A\cup B$ is in a
mixed state, the exact pure-state identity $\mathcal R_\alpha=\mathcal D^{\rm P}_{2-\alpha}$
no longer holds, and the remaining deviations directly reflect the mixedness of the
reduced state. Overall, all indicators capture the decay of entanglement with separation
consistently, with the many-body divergences tracking the logarithmic negativity most
closely.

\subsubsection{Su-Schrieffer-Heeger (SSH) chain}

\begin{figure}
    \centering
    \includegraphics[width=0.9\linewidth]{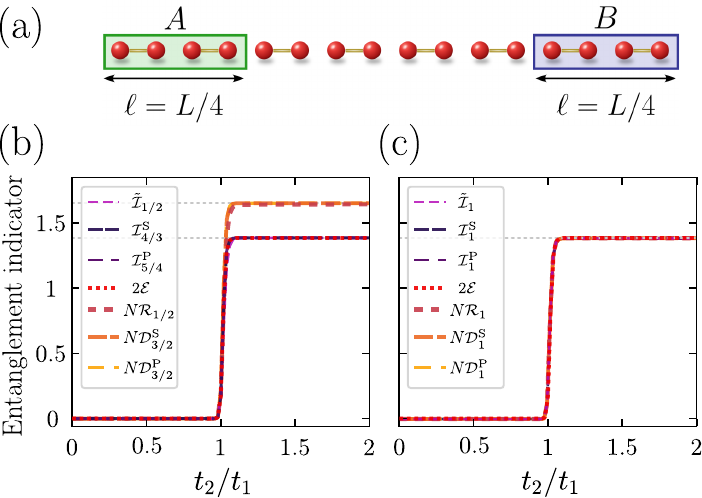}
    \caption{\textbf{Entanglement indicators for disjoint regions across a topological transition.} (a) Setup with two maximally separated disjoint regions $A$ and $B$ of an SSH chain, each of length $l=L/4$ and separated by a distance $d=L/2$. (b), (c) Entanglement indicators with order matching for $\alpha=0.5$ and $\alpha=1$, respectively. All indicators show a step-like change at the transition point $t_2/t_1=1$. For $\alpha=1$, they all reach the universal value $2\ln 2$ in the topological phase. For $\alpha=0.5$, both the one-body and many-body indicators remain step-like, but only the many-body indicators approach $2\ln 2$. This value corresponds to a single nonlocal entangled pair formed by the two localized edge states.
    } \label{fig:SSH_far_A_B}
\end{figure}

To go beyond the single-band chain considered above, which is
gapless for all parameters, we next consider the SSH chain with the Hamiltonian ${\cal H}_{\rm SSH} = - t_1\sum_{j=1}^{L} a_j^\dagger b_j -t_2\sum_{j=1}^{L-1} b_j^\dagger a_{j+1} +{\rm h.c.}
-\mu\sum_{j=1}^{L}\big(n_{a,j}+n_{b,j}\big)$.
By tuning the ratio of inter- to intra-cell hopping, $t_2/t_1$, the SSH chain can be driven from a gapped phase into a critical one, so we
can test whether the correlation-based indicators capture the change in entanglement
scaling that accompanies the closing of the gap. 
As shown in Fig. \ref{fig:SSH}(a),
we consider a tripartite geometry in
which two adjacent blocks $A$ and $B$, each of $\ell=L/4$ unit cells, are placed at the
center of a chain of $L$ unit cells, while the remaining two quarters are traced out. At the critical point $t_2/t_1=1$, all indicators grow
logarithmically with system size [Fig. \ref{fig:SSH}(b)], whereas in the gapped phase,
$t_2/t_1=0.5$, they saturate to $L$-independent values [Fig. \ref{fig:SSH}(c)], in
accordance with the area law in one dimension. The crossover from area-law to
logarithmic scaling is therefore resolved by every indicator. Quantitatively, the three many-body indicators with orders matched
to $\alpha=1/2$, namely $\tilde{\mathcal I}_{1/2}$, $\mathcal I^{\rm S}_{4/3}$ and
$\mathcal I^{\rm P}_{5/4}$, are practically indistinguishable from twice the logarithmic
negativity $2\mathcal E$, including the slope of the logarithmic growth. The one-body
indicators share the same scaling behavior but differ by overall offsets; the largest
deviation occurs for $N\mathcal D^{\rm S}_{3/2}$ in the gapped phase.

The dependence on the hopping ratio, shown in Figs. \ref{fig:SSH}(d)--(f), reveals the full phase diagram. For $t_2=0$, the chain decouples into intra-cell dimers. Since the cuts lie between unit cells, no dimer straddles the boundary between $A$ and $B$, and all indicators vanish. As $t_2/t_1$ increases, the indicators grow and develop a pronounced peak at the critical point $t_2/t_1=1$. Its height increases with $L$, reflecting the logarithmic scaling discussed above, whereas away from the critical point the curves for $L=40$ and $160$ collapse onto each other. In the topological phase, $t_2>t_1$, the indicators saturate at a finite, size-independent value, since inter-cell bonds now straddle the $A|B$ boundary. In the limit $t_1\to0$, a single dimer is shared between $A$ and $B$, and both the mutual information and $2\mathcal E$ approach $2\ln2$. In the von Neumann limit [Fig. \ref{fig:SSH}(d)], all indicators coincide with the mutual information $I_{\rho_G}(A{:}B)$, which follows the same profile as $2\mathcal E$ but with a smaller magnitude, as expected from the different nature of the two quantities. For $\alpha=1/2$, the many-body indicators in Fig. \ref{fig:SSH}(e) reproduce $2\mathcal E$ quantitatively over the entire range of $t_2/t_1$. The one-body indicators in Fig. \ref{fig:SSH}(f) capture the same qualitative features: the onset, the critical peak and the topological plateau. Their values differ more noticeably, however, in particular near the critical point and for $N\mathcal D^{\rm S}_{3/2}$, which grows more slowly in the trivial phase. These deviations are expected, since the pure-state matching of R\'enyi orders is again not exact for the mixed state of $A\cup B$.

When $A$ and $B$ are adjacent blocks touching at the middle of the chain, as discussed above, all entanglement indicators display pronounced peaks at the critical point $t_2/t_1=1$, where the gap closes, and they vanish on both sides of it. The behavior changes qualitatively when the two blocks are maximally separated, i.e., when $A$ and $B$, each of length $\ell=L/4$, are anchored to the left and right ends of the chain and separated by $d=2\ell=L/2$. In the topological phase $t_2>t_1$, the hybridized pair of edge modes then contributes $2\ln 2$ to the entanglement between $A$ and $B$. In contrast, no peak is expected at the critical point, because the critical contribution, which in the adjacent geometry stems from the logarithmic correction to the area law, is strongly suppressed for distant subsystems. The results for order matching with $\alpha=1/2$ and $\alpha=1$ are shown in Figs. \ref{fig:SSH_far_A_B}(b) and (c).

\begin{figure*}[t!]
    \centering
    \includegraphics[width=0.9\linewidth]{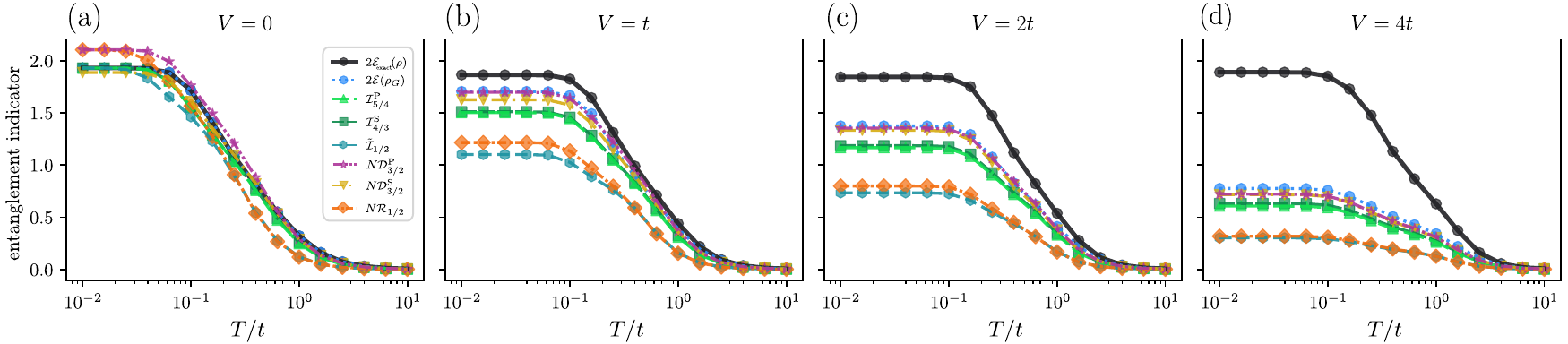} 
\caption{{\bf Entanglement indicators for an interacting chain at finite temperature.}
Indicators between the two halves of a $t$--$V$ chain with $L=10$ sites at half filling, versus temperature, for
(a) $V=0$, (b) $V=t$, (c) $V=2t$ and (d) $V=4t$, obtained by exact diagonalization.
The thick black line is the exact many-body logarithmic negativity $2\mathcal{E}(\rho)$.
All other curves are computed from the correlation matrix, i.e. from the Gaussianized state $\rho_G$. At $V=0$ the state is Gaussian and $\mathcal{E}(\rho_G)=\mathcal{E}(\rho)$.
For $V>0$ all correlation-based quantities track the temperature dependence of $\mathcal{E}(\rho)$ but fall increasingly below it.}
    \label{fig:thermal_tV}
\end{figure*}

All many-body indicators ($2\mathcal{E}$, $\tilde{\mathcal{I}}_\alpha$, $\mathcal{I}_\alpha^{\mathrm{P}}$, and $\mathcal{I}_\alpha^{\mathrm{S}}$) capture the universal value $2\ln 2$ exactly. The one-body indicators reach this value only at $\alpha=1$ and approach different values for $\alpha\neq1$. For $\mathcal{R}_\alpha$, this value can be obtained analytically from its definition through the pinching $\mathcal{P}$, in the limit $t_2/t_1\gg1$. In this limit, the ground state consists of fully occupied dimers on the strong bonds, together with the hybridized edge mode $(|1\rangle+|L\rangle)/\sqrt2$, which is localized on the two end sites. The correlation matrix ${\bf C}$ of $A\cup B$, of dimension $N=2\ell$, therefore decomposes into independent blocks. The edge pair is the only block with coherence between $A$ and $B$. The pinching $\mathcal{P}$ thus affects only this block, changing its eigenvalues from $\{1,0\}$ to $\{1/2,1/2\}$. In addition, each dimer cut by the boundary between a block and the traced-out middle region leaves a single site with occupation $1/2$. Denoting the number of such cut dimers by $n_c$, with $n_c=0$ for odd $\ell$ and $n_c=2$ for even $\ell$, we obtain
$\mathcal{R}_\alpha=\tfrac{1}{1-\alpha}\ln\tfrac{K+4\cdot2^{-\alpha}}{K+2}$
where $N-2+n_c\big(2^{1-\alpha}-1\big)$ collects the contributions of all blocks unaffected by $\mathcal{P}$. For large $N$, this gives
\begin{align}
N\mathcal{R}_\alpha \simeq \frac{2\big(2^{1-\alpha}-1\big)}{1-\alpha},
\end{align}
which equals $2\ln2$ at $\alpha=1$ but $4(\sqrt2-1)\approx1.66$ at $\alpha=1/2$.
Since the edge modes decay as $e^{-n/\xi}$ with localization length $\xi=1/\ln(t_2/t_1)$, corrections to the edge-pair contribution at finite $t_2/t_1$ are exponentially small in $\ell/\xi$. Corrections from the dimers cut at the inner block boundaries enter only through $K$ and are suppressed as $1/N$ in $N\mathcal{R}_\alpha$.

\subsection{Interacting fermions}

As an archetypal model of interacting fermions, we consider the $t$--$V$ chain, i.e.\ spinless fermions with a nearest-neighbor density--density interaction,
\begin{equation}
{\cal H}_{tV} = {\cal H}_{t} + V\sum_{i=1}^{L-1}\Big(n_i-\tfrac12\Big)\Big(n_{i+1}-\tfrac12\Big),
\label{eq:HtV}
\end{equation}
where ${\cal H}_t$ is the tight-binding chain introduced above and $V>0$ ($V<0$) corresponds to repulsive (attractive) interactions.
The constant shifts in the interaction term make the model particle--hole symmetric, so that half filling corresponds to $\mu=0$, which we assume throughout.
Under a Jordan--Wigner transformation, followed by a rotation of every second spin by $\pi$ about the $z$ axis, Eq. \eqref{eq:HtV} maps onto the spin-$\tfrac12$ XXZ Heisenberg chain,
\begin{equation}
{\cal H}_{\rm XXZ} = J\sum_{i=1}^{L-1}\Big(S^x_iS^x_{i+1}+S^y_iS^y_{i+1}+\Delta\, S^z_iS^z_{i+1}\Big),
\end{equation}
with $J=2t$, $\Delta=\frac{V}{2t}$, and 
half filling corresponding to zero magnetization \cite{Giamarchi2003}.
The model is integrable, and its phase diagram at half filling is well known \cite{Haldane1980,Giamarchi2003}.
For $|V|<2t$ ($|\Delta|<1$) the system is a \emph{gapless Luttinger liquid} which corresponds to the critical XY phase of the spin chain. $V=2t$ ($\Delta=1$, the isotropic antiferromagnet) a Kosterlitz--Thouless transition occures which leads into a \emph{gapped charge-density-wave insulator} (the N\'eel antiferromagnet) for $V\geq 2$. Finally, for $V<-2t$ ($\Delta<-1$) the attraction drives phase separation (the ferromagnet), through a first-order transition at $V=-2t$.
Because the transition at $V=2t$ is of Kosterlitz--Thouless type, the CDW gap opens exponentially slowly, and the correlation length remains large above it: $\xi\approx 21$ sites at $V=3t$ and $\xi\approx 5$ at $V=4t$ \cite{JohnsonKrinskyMcCoy1973}.
Since these lengths are comparable to or larger than the chain lengths accessible to exact diagonalization ($L\le 18$), the system still behaves as a critical chain for $V\lesssim 3t$, and clear signatures of the gapped CDW phase appear only for $V\gtrsim 4t$.

\begin{figure*}
\centering\includegraphics[width=0.9\linewidth]{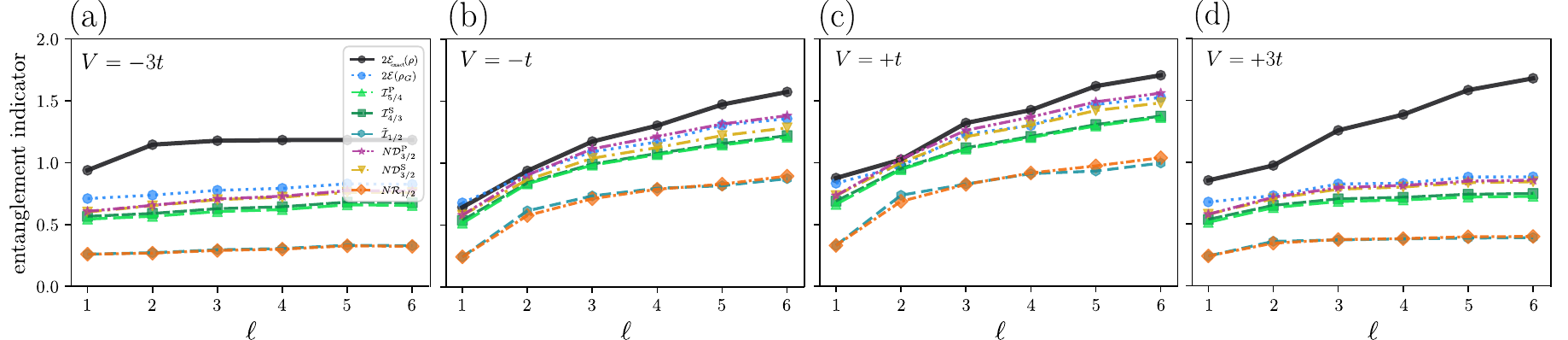} 
    \caption{{\bf Entanglement indicators for an interacting fermionic chain in a tripartite geometry.} Two adjacent blocks $A$ and $B$, each of $\ell$ sites, are placed at the center of a $t$--$V$ chain with $L=18$ sites at half filling. The rest of the chain forms $C$ and is traced out. The exact negativity $2\mathcal{E}(\rho)$ (thick black line) and the correlation-based quantities are shown as functions of $\ell$ in the ground state, for (a) $V=-3t$ (phase-separated regime), (b) $V=-t$ and (c) $V=t$ (Luttinger liquid), and (d) $V=3t$ (CDW side of the transition). For weak/intermediate interactions all quantities grow with $\ell$ together with $\mathcal{E}(\rho)$. For strong interactions they saturate at small $\ell$ and fall well below it.}
    \label{fig:tripartite-tV}
\end{figure*}

We obtain the many-body states by exact diagonalization, which gives both the correlation matrix and the full density matrix, and hence the exact negativity used as a benchmark. Figure \ref{fig:thermal_tV} shows the indicators between the two halves of the system for the thermal state of the $t$--$V$ chain with $L=10$. At $V=0$ the state is Gaussian, so $\mathcal{E}(\rho_G)$ coincides with the exact negativity, and all indicators agree with it closely over the whole temperature range.
Each curve has a low-temperature plateau, which is a finite-size effect: for $T\lesssim T^*\sim v_F/L$ the thermal length $\xi_T\sim v_F/T$ exceeds the system size and the state is essentially the ground state.
Above $T^*$ all quantities decrease approximately linearly in $\ln T$, as expected for a critical chain, and they vanish together for $T\gtrsim t$.
Interactions leave this temperature dependence largely intact: the indicators decrease over the same temperature window as the exact $\mathcal{E}(\rho)$ and vanish at the same scale.
Their magnitudes, however, separate from that of the exact negativity.
The exact ground-state negativity is nearly independent of $V$, whereas all correlation-based quantities, including $\mathcal{E}(\rho_G)$, decrease steadily with $V$.
For a strong interaction, $V=4t$, the divergence-based indicators retain only about $30$--$40\%$ of the exact value. This is expected, since a nearest-neighbor density--density interaction builds up connected higher-order correlations, which the single-particle correlation matrix cannot capture.
The entanglement carried by these correlations is therefore invisible to $\rho_G$.
Consistently, the growing gap between $\mathcal{E}(\rho)$ and $\mathcal{E}(\rho_G)$ follows the growth of the non-Gaussianity, quantified by $D(\rho\|\rho_G)$.

A second feature is the splitting among the indicators themselves.
At $V=0$ and low $T$ the full chain is in a pure Gaussian state.
There, the matched indicators reduce to the same R\'enyi entropy: the many-body ones to $2S_{1/2}(\rho_{G,A})$, and $N\mathcal{D}^{\rm P}_{3/2}$ and $N\mathcal{R}_{1/2}$ to their common one-body counterpart.
When the interaction is switched on, the low-temperature state $\rho$ is still essentially the pure ground state, but $\rho_G$ is no longer pure.
The quantities then split into two groups.
The divergence-based indicators $\mathcal{I}_\alpha$ and $\mathcal{D}_\alpha$ stay close to $\mathcal{E}(\rho_G)$, with $N\mathcal{D}^{\rm P}_{3/2}$ following it almost exactly.
The entropy-based quantities $\tilde{\mathcal{I}}_{1/2}$ and $N\mathcal{R}_{1/2}$, in contrast, are suppressed much more strongly, down to about $15\%$ of $\mathcal{E}(\rho)$ at $V=4t$. The reason is that $\tilde{\mathcal{I}}_\alpha$ and $\mathcal{R}_\alpha$ directly subtract the global R\'enyi entropy of $\rho_G$ (or of $C$).
They therefore count the spurious mixedness of the Gaussianized state against the correlations.
A divergence instead compares $\rho_G$ with its decoupled reference state and is less sensitive to this mixedness.
For interacting systems, the divergence-based indicators are therefore the more reliable choice.

We also consider the indicators between two adjacent blocks $A$ and $B$, with the full chain in its ground state and the remainder $C$ traced out, so that $\rho_{AB}$ is mixed [as in the geometry shown in the inset of Fig.~\ref{fig:SSH}(a)].
The results are shown in Fig.~\ref{fig:tripartite-tV} for $V/t=-3,-1,+1,+3$.
For $V=\pm t$ [panels (b) and (c)], i.e.\ intermediate interactions within the Luttinger-liquid phase ($K=3/2$ and $3/4$, respectively), the exact negativity grows with $\ell$, as expected for a critical chain, and all indicators reproduce this growth.
As in the thermal case, the divergence-based indicators stay close to $\mathcal{E}(\rho_G)$ and to the exact value, while $\tilde{\mathcal{I}}_{1/2}$ and $\mathcal{R}_{1/2}$ are smaller by roughly a factor of two.

For $|V|=3t$ the system lies outside the Luttinger-liquid phase, and area-law entanglement is expected.
At $V=-3t$ [panel (a)] this is indeed observed, as the exact negativity saturates already at $\ell\approx 3$ and all indicators follow it.
At $V=3t$ [panel (d)], by contrast, the exact negativity keeps growing with $\ell$ owing to the large correlation length $\xi\approx 21>L$, whereas the correlation-based indicators saturate at $\ell\approx 3$.
This mismatch is a finite-size effect, since the long-range entanglement in this regime is carried mainly by density correlations, which are not contained in the correlation matrix.
Nevertheless, for block sizes $\ell\gg\xi$, where the exact negativity also saturates, we expect the indicators to agree with it again qualitatively, both showing area-law behavior.

\section{Discussion and outlook}
\label{sec:discussion}

In this work, we have established information-theoretic foundations for correlator-based indicators of mixed-state entanglement in fermionic systems, including interacting ones.
The key ingredient is Gaussianization, which turns the vanishing of the inter-subsystem correlations $C_{AB}$ for separable states into a criterion for entanglement.
We have defined different families of indicators, many-body ones constructed from the Gaussianized density matrix and one-body ones constructed directly from the generalized single-particle density matrix.
Both rely only on two-point correlators, but only the former retain the full many-body structure of the Gaussianized state.
The divergence-based many-body indicators $\mathcal{I}_\alpha$ have the strongest guarantees.
They are non-negative, faithful to $C_{AB}$, additive, and monotone under local Gaussian channels, including local single-particle unitaries and non-selective orbital measurements.
The one-body quantities $\mathcal{D}_\alpha$ and $\mathcal{R}_\alpha$ are simpler and keep non-negativity, faithfulness and unitary invariance.
Their monotonicity is, however, restricted to local orbital measurements, and for $\mathcal{R}_\alpha$ it is established only for $0<\alpha\le1$.
Numerically, all indicators agree closely with the logarithmic negativity for free fermions, and the order matching derived for pure states remains effective for mixed states.
For the interacting $t$--$V$ chain they follow the trends of the exact negativity but increasingly underestimate it as the interaction grows, since part of the entanglement is then carried by higher-order correlations.

These results open several directions for future explorations.
On the theoretical side, we have clarified both the capabilities and the limitations of mixed-state entanglement indicators based solely on two-point correlations.
This provides a natural reference point for systematically improved indicators that incorporate higher-order correlations, for instance in the spirit of the relation between entanglement, fluctuations, and full counting statistics for fermionic models with conservation laws \cite{KlichLevitov2009,SongRachelLeHur2012,Poyhonen2022,Szczepan2025}.
On the numerical side, correlation matrices are among the most natural and least costly outputs of many-body methods, since they coincide with the equal-time single-particle Green's function \cite{Peschel2003,PeschelEisler2009}.
The indicators can therefore be evaluated with tensor networks \cite{VerstraeteMurgCirac2008,Orus2014,Cirac2021}, including DMRG \cite{White1992,White1993,Schollwock2005,Schollwock2011}, quantum Monte Carlo \cite{BSS1981,AssaadEvertz2008,Gull2011}, or dynamical mean-field theory \cite{MetznerVollhardt1989,Georges1996}.
This also extends to higher-dimensional systems \cite{StoudenmireWhite2012,Corboz2010}, quenches and far-from-equilibrium dynamics \cite{Vidal2004,Paeckel2019,Aoki2014}, where the full density matrix is out of reach.
At the same time, such models offer a testbed for assessing how well two-point indicators capture entanglement across different regimes.
On the experimental side, the correlation matrix requires only polynomially many measurements \cite{Gluza2020,Naldesi2023}, which makes the approach a feasible route to detecting mixed-state entanglement in fermionic quantum simulators \cite{GrossBloch2017,Cheuk2015,Parsons2015,Haller2015} at sizes inaccessible to full tomography.

Overall, this work lays the information-theoretic foundations for probing mixed-state entanglement in fermionic systems through two-point correlators.
Although the quantities introduced here are not entanglement measures in the most general sense, they satisfy several of their fundamental requirements under a physically relevant class of local operations.
The restriction to Gaussian operations is particularly natural in this context, since these operations preserve the closed description of the system at the level of two-point correlations without coupling it to higher-order correlators.
We envision the present framework as a starting point for broader theoretical, numerical and experimental investigations of mixed-state entanglement in fermionic many-body systems.
Its practical relevance becomes most pronounced at system sizes beyond the reach of full state tomography or direct evaluation of conventional entanglement measures.
In such regimes, correlator-based indicators can provide valuable insight into the entanglement of quantum states at a substantially reduced computational and experimental cost.

\section{Conclusions}
\label{sec:conclusions}

We have shown that the correlation matrix alone can certify mixed-state entanglement in arbitrary, interacting fermionic systems, and we have derived practical formulas for mixed-state entanglement indicators directly in terms of the correlation matrix, applicable to general fermionic states.
The framework is built on three fundamental pillars.
Every state has a unique Gaussianized counterpart, parity superselection forces the inter-subsystem correlations to vanish for separable states, and Gaussianization commutes with decoupling and with the relevant local operations.
On this basis, we have constructed many-body and one-body indicators from R\'enyi divergences and entropies, given them in closed form as simple matrix functions of the correlation matrix, and established which properties of entanglement measures they satisfy.
The indicators closely reproduce the logarithmic negativity for free fermions.
In interacting chains they follow its trends, while their deviation from it exposes the entanglement that resides in higher-order correlations.

Our results establish the reach and the limits of what two-point correlations can reveal about mixed-state entanglement, and they offer a practical diagnostic where tomography is inaccessible or very costly. Just as correlation-matrix formulas for the entanglement entropy of free fermions have become standard tools in condensed matter and topological physics, the indicators introduced here substantially extend this practical framework to mixed states and interacting systems. Since correlation matrices are among the most natural outputs of many-body numerical methods and are accessible with polynomially many measurements in quantum simulators, the indicators can probe mixed-state entanglement in regimes that have so far been inaccessible, including higher dimensions, larger systems and nonequilibrium dynamics. At the same time, the framework provides a reference point for systematically improved indicators that include higher-order correlations.
We therefore expect it to serve as a basis for theoretical, numerical and experimental studies of mixed-state entanglement in fermionic many-body systems.
\appendix

\section{Correlation-matrix form of $\mathcal I_\alpha$}
\label{app:I_alpha}

In this appendix, we show that both R\'enyi divergences entering $\mathcal I_\alpha$ can
be evaluated with $N\times N$ matrices only. Throughout, we use the matrix
${\bf G}={\bf C}^T$, with elements $G_{ij}=\langle c_j^\dagger c_i\rangle$, in which the
formulas below take their simplest form. As shown at the end, the final expressions
are unchanged when ${\bf G}$ is replaced by ${\bf C}$.

For an invertible $N\times N$ matrix ${\bf X}$, we define the Fock-space operator
\begin{equation}
  \Omega({\bf X})=\exp\Big(\sum_{ij}(\ln{\bf X})_{ij}\,c_i^\dagger c_j\Big),\label{eq:Fock-space operator}
\end{equation}
which is basically the second quantization of ${\bf X}$  acting on the single-particle sector as
${\bf X}$ itself. These operators obey three elementary
rules \cite{Klich2003,Tagliacozzo2022}:
\begin{align}
  \Omega({\bf X})\,\Omega({\bf Y})&=\Omega({\bf X}{\bf Y}), \label{eq:Omega_product}\\
  \Omega({\bf X})^\alpha&=\Omega({\bf X}^\alpha)\quad({\bf X}>0), \label{eq:Omega_power}\\
  \mathrm{Tr}\,\Omega({\bf X})&=\det(\mathbbm 1+{\bf X}). \label{eq:Omega_trace}
\end{align}
The first rule states that $\Omega$ is a representation of the group of invertible
matrices on Fock space, and the second follows from it. The third is most easily seen in
the eigenbasis of ${\bf X}$, with eigenvalues $x_k$, where
$\Omega({\bf X})=\prod_k x_k^{\hat n_k}$, so that the Fock-space trace factorizes into
$\prod_k(1+x_k)$.

The Gaussian state with correlation matrix ${\bf G}$ can be written as
\begin{equation}\label{eq:rhoG_Omega}
  \rho_G=\det(\mathbbm 1-{\bf G})\,\Omega({\bf K}),\qquad
  {\bf K}={\bf G}(\mathbbm 1-{\bf G})^{-1}.
\end{equation}
By Eq. \eqref{eq:Fock-space operator}, $\Omega({\bf K})=\exp\big(-\sum_{ij}h_{ij}c_i^\dagger c_j\big)$
with ${\bf h}=-\ln{\bf K}$ corresponding to the
single-particle entanglement Hamiltonian of $\rho_G$, and $\det(\mathbbm 1-{\bf G})$
is the inverse partition function. 
Since $\det(\mathbbm 1-{\bf G})=\det(\mathbbm 1-{\bf C})$ and the transposition can be absorbed into a redefinition of the entanglement Hamiltonian, $\rho_G$ can equally be expressed directly in terms of ${\bf C}$, as in Eq.~\eqref{eq:rhoG_main} of the main text.
In the natural-orbital basis, the eigenvalues of
${\bf K}$ are Boltzmann factors, $K_k=e^{-\xi_k}$, where $\xi_k$ are the single-particle
entanglement energies, and the mode occupations follow the Fermi--Dirac distribution,
$n_k=f_{\rm FD}(\xi_k)=1/(1+e^{\xi_k})$. This gives $K_k=n_k/(1-n_k)$, consistent with
${\bf K}={\bf G}(\mathbbm 1-{\bf G})^{-1}$, and
$\det(\mathbbm 1-{\bf G})=\prod_k(1-n_k)=\prod_k(1+e^{-\xi_k})^{-1}$, as required for
normalization. Likewise, the reference state $\rho_{G,A}\otimes\rho_{G,B}$ is the Gaussian state with the
block-diagonal correlation matrix ${\bf G}_{\rm d}={\bf G}_{AA}\oplus{\bf G}_{BB}$, so it
takes the same form with ${\bf K}_{\rm d}={\bf G}_{\rm d}(\mathbbm 1-{\bf G}_{\rm d})^{-1}$.

Having both Gaussianized state $\rho_G$ and the decoupled reference state described fully in terms of correlation matrix as in Eq. \eqref{eq:rhoG_Omega}, the divergences can be expressed as the following. 

For the argument of Petz divergence, using Eqs. \eqref{eq:Omega_product} and \eqref{eq:Omega_power}, we obtain
\begin{align}    
  &\rho_G^\alpha\,(\rho_{G,A}\otimes\rho_{G,B})^{1-\alpha}
  =\det(\mathbbm 1-{\bf G})^\alpha
  \nonumber\\
  & \qquad\qquad\qquad\times \det(\mathbbm 1-{\bf G}_{\rm d})^{1-\alpha}\,
  \Omega\big({\bf K}^\alpha{\bf K}_{\rm d}^{1-\alpha}\big),
\end{align}
and the trace follows from Eq. \eqref{eq:Omega_trace}, which after some simple algebra results in:
\begin{align}
  \mathcal I^{\rm P}_\alpha=
  \tfrac{1}{\alpha-1}\ln\det{\bf M}_\alpha^{\rm P}
  \equiv
  \tfrac{1}{\alpha-1}{\rm Tr}\ln{\bf M}_\alpha^{\rm P}
  ,
\label{eq:I_Petz_C}\end{align}
where ${\bf M}_{\alpha}$ is given by Eq. \eqref{eq:M_alpha_Petz} for $G$.

Similarly for Sandwiched divergence, the operator becomes
\begin{equation}
  \sigma^{s}\rho_G\,\sigma^{s}
  =\det(\mathbbm 1-{\bf G}_{\rm d})^{2s}\det(\mathbbm 1-{\bf G})\,
  \Omega\big({\bf K}_{\rm d}^{s}{\bf K}\,{\bf K}_{\rm d}^{s}\big),
\end{equation}
where $s=(1-\alpha)/(2\alpha)$ and the reference state is denoted as $\sigma=\rho_{G,A}\otimes\rho_{G,B}$ for compactness.
The matrix ${\bf X}={\bf K}_{\rm d}^{s}{\bf K}\,{\bf K}_{\rm d}^{s}$ is positive, so
Eq. \eqref{eq:Omega_power} applies to the $\alpha$-th power, which leads to
\begin{align}
  \mathcal I^{\rm S}_\alpha=\frac{1}{\alpha-1}
  &
  \Big[\alpha\ln\det(\mathbbm 1-{\bf G})
  +(1-\alpha)\ln\det(\mathbbm 1-{\bf G}_{\rm d})\nonumber\\
  & +\ln\det\big(\mathbbm 1+({\bf K}_{\rm d}^{s}{\bf K}\,{\bf K}_{\rm d}^{s})^\alpha\big)\Big].
  \label{eq:I_sandwiched_C}
\end{align}
One might say that the three terms in Eq. \eqref{eq:I_sandwiched_C} can also be combined into a
single determinant, $\mathcal I^{\rm S}_\alpha=\ln\det\widetilde{\bf M}^{\rm S}_\alpha/(\alpha-1)$,
e.g., with
$\widetilde{\bf M}^{\rm S}_\alpha=(\mathbbm 1-{\bf G})^{\alpha}\big[\mathbbm 1+({\bf K}_{\rm d}^{s}{\bf K}\,{\bf K}_{\rm d}^{s})^\alpha\big](\mathbbm 1-{\bf G}_{\rm d})^{1-\alpha}$.
However, this form will be merely formal one
unlike in the Petz case. In fact, such a $\widetilde{\bf M}^{\rm S}_\alpha$
will not be unique, since any reordering of the factors yields the same determinant. Moreover, ${\bf K}$
cannot be eliminated from it and its trace is not related to the one-body divergence
$\mathcal D^{\rm S}_\alpha$.

Since transposition leaves determinants unchanged and, by
$\det(\mathbbm 1+{\bf X}{\bf Y})=\det(\mathbbm 1+{\bf Y}{\bf X})$, maps the matrix products
inside the last determinants of Eqs. \eqref{eq:I_Petz_C} and \eqref{eq:I_sandwiched_C}
onto products of the same form, we may simply replace ${\bf G}$ by ${\bf C}={\bf G}^T$ in
both equations. In the Petz case, this reveals a close structural relation between the
many-body and one-body divergences for arbitrary $\alpha$, as both are determined by the
same matrix ${\bf M}_\alpha$ of Eq. \eqref{eq:M_alpha_Petz}. The many-body (Fock-space)
trace becomes a determinant of this single-particle matrix, and since
$\ln\det{\bf M}_\alpha=\mathrm{Tr}\ln{\bf M}_\alpha$, $\mathcal I^{\rm P}_\alpha$ is a
\emph{sum of logarithms}, whereas $\mathcal D^{\rm P}_\alpha$ is the \emph{logarithm of a sum}.
Finally, in the limit $\alpha\to1$, both $\mathcal I^{\rm P}_\alpha$ and
$\mathcal I^{\rm S}_\alpha$ reduce to
$\mathcal S({\bf C}_{AA})+\mathcal S({\bf C}_{BB})-\mathcal S({\bf C})=I_{\rho_G}(A{:}B)$,
which equals $N\mathcal D_1=N\mathcal R_1$.

\section{Details of the monotonicity proof for ${\cal R}_\alpha$}
\label{app:monotonicity-R}

To complete the steps left out in the main text, we first show that Eq.~\eqref{eq:inequality-submodularity-pinching} implies that ${\cal R}_\alpha$ is monotonic for $0<\alpha<1$.
The indicator in Eq.~\eqref{eq:Renyi_for_correlations} can be written in terms of the trace functional ${\cal F}_{\alpha}$ as
\begin{align}
\mathcal{R}_\alpha({\bf C}) = \frac{1}{1-\alpha}\,\ln\frac{{\cal F}_\alpha(\mathcal{P}{\bf C})}{{\cal F}_\alpha({\bf C})} .
\end{align}
Since $1/(1-\alpha)>0$ for $\alpha<1$ and ${\cal F}_\alpha>0$, the monotonicity condition under a single-orbital measurement, $\mathcal{R}_\alpha(\mathcal{M}{\bf C})\le\mathcal{R}_\alpha({\bf C})$, is equivalent to
\begin{align}
\label{eq:inequality-multiplicative}
  {\cal F}_\alpha({\bf C})\,{\cal F}_\alpha(\mathcal{P}\mathcal{M}{\bf C})\;\le\;{\cal F}_\alpha(\mathcal{P}{\bf C})\,{\cal F}_\alpha(\mathcal{M}{\bf C}).
\end{align}

Now assume that ${\cal F}_\alpha$ is submodular, which, as shown in the main text, is equivalent to Eq.~\eqref{eq:inequality-submodularity-pinching}. This inequality can be rewritten as
\begin{align}
\label{eq:inequality-pinching-subtracted}
  {\cal F}_\alpha(\mathcal{P}\mathcal{M}{\bf C})
  -
  {\cal F}_\alpha(\mathcal{P}{\bf C})
  \;\le\;
  {\cal F}_\alpha(\mathcal{M}{\bf C})
  -
  {\cal F}_\alpha({\bf C})
  .
\end{align}
Both sides of this inequality are non-negative. This follows from the majorization and Schur-concavity discussed in  Subsec. \ref{sec:Non-negativity}, which implies that ${\cal F}_\alpha$ does not decrease under any pinching. Recall that the measurement ${\cal M}$ is itself a pinching that commutes with ${\cal P}$, so $\mathcal{P}\mathcal{M}{\bf C}$ is a pinching of $\mathcal{P}{\bf C}$.
We now multiply the left-hand side of Eq.~\eqref{eq:inequality-pinching-subtracted} by ${\cal F}_\alpha({\bf C})$ and the right-hand side by ${\cal F}_\alpha({\cal P}{\bf C})$. Since $0<{\cal F}_\alpha({\bf C})\leq {\cal F}_\alpha({\cal P}{\bf C})$ and both sides are non-negative, the inequality is preserved, and after canceling the common term ${\cal F}_\alpha({\bf C}){\cal F}_\alpha({\cal P}{\bf C})$ we obtain Eq.~\eqref{eq:inequality-multiplicative}.
This completes the first step of the proof. To show the monotonicity of ${\cal R}_{\alpha}$, it suffices to show that ${\cal F}_{\alpha}$ is submodular.

The second step left out in the main text is the derivation of the integral form in Eq.~\eqref{eq:matrix-integral-form}.
It originates from the following integral representation of the power function $x^\alpha$ for $x\ge0$ and $0<\alpha<1$,
\begin{align}\label{eq:integral-form}
    x^{\alpha} = \frac{\alpha\sin\alpha\pi}{\pi}\int_0^\infty dt\: t^{\alpha-1}\,\ln\Big(1+\frac{x}{t}\Big).
\end{align}
For our purpose, the key feature of this representation is that it expresses the power function as an integral of a logarithmic function with positive weights.
To verify it, note that both sides vanish at $x=0$. For $x>0$ we substitute $t=xu$, which leads to
\begin{align}
    1= \frac{\alpha\sin\alpha\pi}{\pi}\int_0^\infty du\: u^{\alpha-1}\,\ln\Big(1+\frac{1}{u}\Big).\nonumber
\end{align}
The integral on the right-hand side can be evaluated by first integrating by parts, where the boundary terms vanish for $0<\alpha<1$, and then using the standard beta-function identity
\begin{align}
    \int_0^\infty du\;\frac{u^{\alpha-1}}{1+u}
=\Gamma(\alpha)\Gamma(1-\alpha)
=\frac{\pi}{\sin\pi\alpha},
\end{align}
which proves Eq.~\eqref{eq:integral-form}.
The identity extends to matrices because both sides depend only on the eigenvalues $\lambda_k\ge0$ of the Hermitian matrix ${\bf C}$. Applying the scalar formula~\eqref{eq:integral-form} to each eigenvalue and summing gives $\sum_k \ln(1+\lambda_k/t) = {\rm Tr}\ln(\mathbbm{1}+{\bf C}/t) = \ln\det(\mathbbm{1}+{\bf C}/t)$, which yields Eq.~\eqref{eq:matrix-integral-form}.
We note that the same expression holds for any principal submatrix of ${\bf C}$, since $\mathbbm{1}+{\bf C}_S/t=(\mathbbm{1}+{\bf C}/t)_S$.

\section{Pure-state limit and matching of R\'enyi orders}
\label{app:pure}

Here, we evaluate all indicators for pure states, where they reduce to
R\'enyi entropies of the subsystem, possibly of different orders. This allows us to
identify which members of the different families should be compared with each other,
and it clarifies the role of the R\'enyi index.

The Gaussianized state $\rho_G$ is pure if and only if ${\bf C}$ is a projector, i.e.,
all its eigenvalues are $0$ or $1$. In that case, the natural orbitals are definitely
occupied or empty, and $\rho$ itself is the corresponding Slater determinant, so that
$\rho=\rho_G$. Then as a projector it should satisfy ${\bf C}^2={\bf C}$, from which we obtain the identities
${\bf C}_{AA}-{\bf C}_{AA}^2={\bf C}_{AB}{\bf C}_{BA}$ and
${\bf C}_{BB}-{\bf C}_{BB}^2={\bf C}_{BA}{\bf C}_{AB}$ for the blocks.
Hence, that every eigenvalue
$\nu_k\in(0,1)$ of ${\bf C}_{AA}$ is accompanied by an eigenvalue $1-\nu_k$ of
${\bf C}_{BB}$. The state thus decomposes into independent pairs of modes, one in $A$ and
one in $B$, sharing one particle, together with unentangled modes that are empty or
occupied. The Schmidt values $\lambda_i$ of $\rho_G$ are the eigenvalues of
$\rho_{G,A}$, and its R\'enyi entropies follow from the spectrum of ${\bf C}_{AA}$,
\begin{equation}\label{eq:Sq_pure}
  S_q(\rho_{G,A})
  =\tfrac{1}{1-q}\ln
  \sum_k \lambda_k^q
  =\tfrac{1}{1-q}\sum_k\ln\big[\nu_k^q+(1-\nu_k)^q\big],
\end{equation}
with $S_q(\rho_{G,A})=S_q(\rho_{G,B})$. Also, for pure states, the fermionic logarithmic negativity reduces to
$\mathcal E=S_{1/2}(\rho_{G,A})$ \cite{Shapourian2019}.

For the entropy-based quantity, $S_\alpha(\rho_G)=0$ immediately gives
\begin{equation}
  \tilde{\mathcal I}_\alpha=2S_\alpha(\rho_{G,A}).
\end{equation}
For the divergences, we write $\rho_G=|\psi\rangle\langle\psi|$ with
$|\psi\rangle=\sum_i\sqrt{\lambda_i}\,|i_A\rangle|i_B\rangle$. The reference
$\sigma=\rho_{G,A}\otimes\rho_{G,B}$ has eigenvalue $\lambda_i\lambda_j$ on
$|i_A\rangle|j_B\rangle$, and since $|\psi\rangle$ only involves the diagonal terms
$i=j$, one finds $\langle\psi|\sigma^p|\psi\rangle=\sum_i\lambda_i^{1+2p}$ for any power
$p$. Hence, for the Petz and sandwiched divergences
we have
\begin{align}
&\mathrm{Tr}\,\rho_G^\alpha\sigma^{1-\alpha}=\langle\psi|\sigma^{1-\alpha}|\psi\rangle
=\sum_i\lambda_i^{3-2\alpha}\\
&
\mathrm{Tr}(\sigma^s\rho_G\sigma^s)^\alpha=\langle\psi|\sigma^{2s}|\psi\rangle^\alpha
=\big(\sum_i\lambda_i^{(2-\alpha)/\alpha}\big)^\alpha
\end{align}
Comparing with Eq. \eqref{eq:Sq_pure},
\begin{equation}\label{eq:I_pure}
  \mathcal I^{\rm P}_\alpha=2S_{3-2\alpha}(\rho_{G,A}),\qquad
  \mathcal I^{\rm S}_\alpha=2S_{(2-\alpha)/\alpha}(\rho_{G,A}).
\end{equation}
All three many-body quantities therefore reduce to twice a R\'enyi entropy of the subsystem, but of different orders.

Equating the orders in Eq. \eqref{eq:I_pure} with that of $\tilde{\mathcal I}_\alpha$
shows that, for all pure states,
\begin{equation}\label{eq:matching}
  \tilde{\mathcal I}_\alpha
  =\mathcal I^{\rm S}_{2/(1+\alpha)}
  =\mathcal I^{\rm P}_{(3-\alpha)/2}
  =2S_\alpha(\rho_{G,A}).
\end{equation}
These are the natural combinations to compare for mixed states, since any difference
between them is then a genuine effect of mixedness. In particular, for $\alpha=1/2$,
\begin{equation}
  \tilde{\mathcal I}_{1/2}=\mathcal I^{\rm S}_{4/3}=\mathcal I^{\rm P}_{5/4}=2\mathcal E,
\end{equation}
so these members coincide with twice the fermionic logarithmic negativity on pure
states. At $\alpha=1$, all reduce to the mutual information $\mathcal I^{\rm P}_1=\mathcal I^{\rm S}_1=\tilde{\mathcal I}_1=2S_1(\rho_{G,A})$.

The mapping in pure state limit also clarifies the role of the R\'enyi index. The sandwiched divergence with
$\alpha\in[1/2,2]$ corresponds to entropy orders $q=(2-\alpha)/\alpha\in[0,3]$, and the
Petz divergence with $\alpha\in(0,3/2]$ to $q=3-2\alpha\in[0,3)$. In particular, the range
$\alpha>2$, where $\tilde{\mathcal I}_\alpha$ ceases to be non-negative, corresponds to
sandwiched orders $\alpha\in[1/2,2/3)$, where $\mathcal I^{\rm S}_\alpha$ is
well behaved. Conversely, for $\alpha>2$ (sandwiched) or $\alpha>3/2$ (Petz), the
effective order $q$ becomes negative. 

Next we consider one-body indicators 
${\cal R}_\alpha$ and ${\cal D}_\alpha$. When ${\bf C}$ is a projector, the one-body density matrix $\hat\Gamma$ is also a projector divided by $N$. Moreover,
$\mathrm{Tr}\big[{\bf C}^\alpha+(\mathbbm 1-{\bf C})^\alpha\big]=N$ for all $\alpha$ which implies ${\cal S}_{\alpha}({\bf C})=\tfrac{1}{1-\alpha}\ln N$. Therefore, we can write
\begin{equation}
  \mathcal R_\beta=\frac{1}{1-\beta}\ln\Big[\frac1N\sum_j f_\beta(\nu_j)\Big],
\end{equation}
with $\{\nu_j\}$ indicating the spectrum of decoupled corelation matrix ${\bf C}_d$
or equivalently the union of spectra of ${\bf C}_{AA}$ and ${\bf C}_{BB}$, and
$f_\beta(x)=x^\beta+(1-x)^\beta$. For the Petz divergence, ${\bf C}^\alpha={\bf C}$, and the diagonal elements of ${\bf C}$
in the eigenbasis of ${\bf C}_{\rm d}$ are just the $\nu_j$, since these eigenvectors lie
within $A$ or $B$. Hence
$\mathrm{Tr}\,\big({\bf C}\,{\bf C}_{\rm d}^{1-\alpha}\big)=\sum_j\nu_j^{2-\alpha}$, and similarly
for the hole block, so that
\begin{equation}
  \mathcal D^{\rm P}_\alpha=\frac{1}{\alpha-1}\ln\Big[\frac1N\sum_j f_{2-\alpha}(\nu_j)\Big]
  =\mathcal R_{2-\alpha}.
\end{equation}
The one-body pair is thus matched by $\beta=2-\alpha$, in analogy with
Eq. \eqref{eq:matching}. For the sandwiched divergence version of one-body indicator we find
\begin{equation}
  \mathcal D^{\rm S}_\alpha=\frac{1}{\alpha-1}\ln\Big[\frac1N\sum_j f_{1/\alpha}(\nu_j)^{\alpha}\Big],
\end{equation}
which involves $(f_{1/\alpha})^{\,\alpha}$ rather than a single $f_\beta$ and unfortunately
cannot be matched to $\mathcal R_\beta$ for any order.

Finally, regarding potential matching between
many-body and one-body indicators in the pure-state limit, one can see that they are not related for general orders. The reason is that 
the many-body quantities reduce to entropies of the many-body Schmidt spectrum,
$\sum_i\lambda_i^q=\prod_k f_q(\nu_k)$, while the one-body quantities involve the
normalized sum $\tfrac1N\sum_j f_\beta(\nu_j)$. 
But as we have seen in the main text, they all coincide at $\alpha=1$, up to the factor $N$:
$\mathcal D_1=\mathcal R_1=\mathcal I_1/N$.

\bibliography{refs}
\end{document}